\documentclass[runningheads]{llncs}

\usepackage[utf8]{inputenc}
\usepackage[T1]{fontenc}
\usepackage{lmodern}
\usepackage{amsmath,amssymb}
\usepackage{booktabs,longtable,array}
\usepackage{xspace}
\usepackage[table]{xcolor}
\usepackage[pass]{geometry}%
\usepackage{microtype}
\usepackage[hyphens]{url}
\usepackage[hidelinks]{hyperref}
\usepackage[capitalise,noabbrev]{cleveref}

\newcommand{\LTL}{\textsf{LTL}\xspace}
\newcommand{\LTLf}{\textsf{LTL}\ensuremath{_f}\xspace}
\newcommand{\PPLTL}{\textsf{PPLTL}\xspace}
\newcommand{\LTLfp}{\textsf{LTL}\ensuremath{_f^{+}}\xspace}
\newcommand{\PPLTLp}{\textsf{PPLTL}\ensuremath{^{+}}\xspace}

\newcommand{\Ev}{\ensuremath{\mathsf{F}}\xspace}
\newcommand{\Alw}{\ensuremath{\mathsf{G}}\xspace}

\newcommand{\dataset}{\textup{\textsc{SyntZoo}}\xspace}%

\newcommand{\ovFamilies}{116\xspace}

\newcommand{\ovFilesLTL}{13\,377\xspace}
\newcommand{\ovFilesLTLf}{32\,161\xspace}
\newcommand{\ovFilesPlus}{17\,962\xspace}
\newcommand{\ovFiles}{63\,500\xspace}
\newcommand{\ovSources}{108\xspace}
\newcommand{\ovTypeAdopted}{46\xspace}
\newcommand{\ovTypeFormalised}{17\xspace}
\newcommand{\ovTypeInspired}{44\xspace}
\newcommand{\ovTypeOwn}{9\xspace}
\newcommand{\ovDomains}{15\xspace}
}
\definecolor{ovshade}{RGB}{25,80,120}
\newlength{\ovwidth}
\newcommand{\ovname}[1]{\rowcolor{ovshade!9}\texttt{\bfseries #1}}
\newcommand{\ovlabel}[1]{\textcolor{ovshade}{\textsf{\scriptsize\bfseries #1:}}}
\newcommand{\ovbody}[1]{\multicolumn{4}{p{\dimexpr\linewidth-2\tabcolsep}}{\footnotesize #1}}
\newcommand{\ovcategory}[1]{\multicolumn{4}{l}{\bfseries #1}}
\newenvironment{ovtable}{\small\setlength{\LTcapwidth}{\linewidth}%
  \setlength{\ovwidth}{\dimexpr\linewidth-8\tabcolsep-16mm}%
  \longtable{>{\raggedright\arraybackslash}p{.30\ovwidth}>{\raggedright\arraybackslash}p{16mm}%
    >{\raggedright\arraybackslash}p{.19\ovwidth}>{\raggedright\arraybackslash}p{.51\ovwidth}}}{\endlongtable}

\title{\dataset: Synthesis Benchmarks from the Wild}
\titlerunning{\dataset: Synthesis Benchmarks from the Wild}
\author{Maximilian Prokop}
\authorrunning{Maximilian Prokop}
\institute{Technical University Munich, Masaryk University Brno\\\email{prokopm@in.tum.de}}

\newcommand{\syntzooversion}{1.0.0}
\newcommand{\releaseurl}{\url{https://gitlab.com/live-lab/software/synthesis-data/-/releases}}

\begin{document}
\maketitle

\begin{abstract}
We present \dataset, a collection of benchmarks for reactive synthesis.
It contains \ovFamilies parametric families with a total of \ovFiles specifications in \LTL, \LTLf, and the prefix-quantified logics \LTLfp and \PPLTLp, covering \ovDomains domains ranging from hardware, over robotics and medical devices, to smart contracts and games.
The families are (i) adopted directly from the literature, (ii) formalised from precise sources such as papers or standards, (iii) inspired by the literature but modelled by us, or (iv) of our own design.
To validate the benchmarks, we kept synthesis tools in the loop throughout the modelling and replayed synthesised \LTL controllers against the intended behaviour.
Furthermore, almost every specification comes with an expected verdict.
The collection is available at \releaseurl.
\end{abstract}

\section{Introduction}
\label{sec:ov-glance}
Reactive synthesis automatically constructs a system that satisfies a temporal specification against every behaviour of its environment~\cite{pnueli1989synthesis}.
It has been studied for \LTL on infinite traces, for \LTLf on finite traces~\cite{degiacomo2015synthesis}, and recently for \LTLfp and \PPLTLp~\cite{aminof2025ltlfplus}, and tools improve every year, as the competition SYNTCOMP~\cite{jacobs2024syntcomp} shows.
Many papers from robotics, planning, hardware design or business processes describe problems that could be solved by synthesis, but their specifications rarely reach the benchmark sets.
This collection aims to close this gap.

We present \dataset, a dataset that covers a whole zoo of practical specifications for reactive synthesis.
The domains covered range from hardware components such as bus arbiters, controllers such as railway interlockings and pacemakers, several robotic domains such as warehouse robots, smart contracts and multiple well-known games such as Nim.
It consists of \ovFamilies parametric families in \ovDomains domains, with \ovFilesLTL specifications in \LTL, \ovFilesLTLf in \LTLf and \ovFilesPlus in the prefix-quantified logics \LTLfp and \PPLTLp.
Most of them are based on published benchmarks, papers, standards or requirement documents.

In this report, we explain the origin and modelling process of the benchmarks (\cref{sec:ov-modelling}), and how we validated them (\cref{sec:ov-validation}).
\Cref{sec:ov-guide} is a short guide to using the benchmark collection.
The appendix provides a full table of every family, its sources, and what we changed, adapted, or sometimes even repaired.

\section{Sources and Modelling}
\label{sec:ov-modelling}

\paragraph{Where the benchmarks come from.}
The starting point was a survey of about two hundred papers that use \LTL, \LTLf or \LTLfp as a specification
language, in synthesis, planning, reinforcement learning, business processes and robotics, together with the
SYNTCOMP benchmark repository~\cite{syntcomp_bench}. The papers were found by an AI-assisted search of the proceedings of the past
decade for applications of \LTL and \LTLf: AI conferences (IJCAI, AAAI, KR, ICAPS, ECAI) for \LTLf, and CAV, TACAS
and related formal-methods conferences for both logics.
We distinguish four types of families, depending on how much of the formula comes from the source (see \cref{app:ov-types} and \cref{app:ov-tables} for a more thorough description and which family falls into which category).
For \ovTypeAdopted families, the formulas are \emph{adopted} from the source.
They are already published there, or follow directly from a published formal model such as a planning domain, and we re-create them and add parameters.
Examples are the SYNTCOMP arbiters and the AMBA arbiter~\cite{jobstmann2007phd,bloem2012gr1}, the counter and Nim games of the \LTLf literature~\cite{tabajara2019partitioning}, the FOND-SAT planning domains~\cite{geffner2018fondsat} and the robot mission patterns~\cite{menghi2021missions}.
Where the original instances are available, we check ours against them.
Another \ovTypeFormalised families are \emph{formalised}.
Here, the source specifies the problem precisely, for example in a requirement document or a standard, but does not say how to express it as a temporal formula, so we do this requirement by requirement.
This includes the ABZ case studies (landing gear, hemodialysis, exterior lights, ERTMS, ventilator, highway safety), a flight guidance system by NASA, RFC~9293, the PLCopen safety blocks and the RISC-V interrupt controller~\cite{riscvplic}.
Furthermore, \ovTypeInspired families are \emph{inspired} by their source.
In this case, the source only describes a \emph{situation} (i.e.\ some interaction between a system and its environment that can be modelled as temporal synthesis), and we add what is missing, for example the goal or the behaviour of the environment.
These sources are often open designs, standards and textbooks, such as the OpenTitan hardware blocks~\cite{opentitan}, the JEDEC DDR timing rules~\cite{jesd79} or the principles of railway signalling~\cite{pachl2015railway}.
Sometimes the source also studies a different problem, and we first have to turn it into a synthesis problem, for instance by replacing a probabilistic environment with an adversarial one, as for the manufacturing of electric motors~\cite{degiacomo2024services}.
Finally, \ovTypeOwn families are our \emph{own} design, mostly patterns, stress tests and situations that exercise certain features of synthesis.
In total, the families cite \ovSources sources.
This leaves us with many suitable situations that are now to be modelled as temporal synthesis problems.

\paragraph{Modelling with arenas.}
Most situations have some sort of state that can be changed by both players.
This could be a robot's position and battery level, the phase of a sequencer, the
fill level of a FIFO, or the occupancy of a track section.
Furthermore, these changes happen w.r.t.\ fixed dynamics of the system.
The robot can only move to adjacent positions, the FIFO fill level changes in a determined way when a push or pop operation occurs, and a train does not disappear but needs to leave through some exit.
Most families describe this state and dynamics as an \emph{arena}, which is a transition system induced by (i) finite-domain state variables, (ii) actions of the system and of the environment, and (iii) the rules that say which actions are legal and how they change the state.
For a robot that visits items on a grid while a human walks around, the state is the two positions, the robot's action is a move, the human's action is a move that never enters the robot's cell, and a goal could be to reach several items while never colliding with the human.

Most specifications have the typical form $A \rightarrow G$, where $A,G$ are formulae.
The system has to satisfy the guarantees $G$, but only if the environment satisfies the assumptions $A$.
In the example, the robot guarantees to visit all items without a collision, and it may assume that the human never walks into it.
Without this assumption, the human could cause a collision that the robot may not be able to prevent.
Both the assumptions and the guarantees are stated on top of the arena, and the arena is compiled into formulas.

\paragraph{Encodings.}
The same problem can be compiled in several \emph{encodings}, which differ in two aspects.
The first is how values of arena state variables are represented by Boolean variables.
For example, a battery level between 0 and 7 can be represented by one variable per value, of which exactly one is true (\emph{one-hot}, 8 variables), or as a \emph{binary} number (3 variables).
The same choice exists for the actions of each player (e.g.\ having 4 different variables for left, right, up, and down or numbering them and using 2 variables to represent the number).

The second aspect is which player \emph{tracks} the arena, i.e.\ owns the variables of the state and has the obligation to set and update them correctly.
If the environment tracks, the dynamics of the arena are an assumption, and if the system tracks, they are a guarantee.
In other words, if the player who owns the arena variables tries to cheat by setting them to something that does not respect the dynamics, for example by letting the robot jump across the grid, they lose immediately, so they are incentivised to comply with the dynamics.
This also changes what a strategy of the system has to do.
If the environment tracks, the strategy reads the current state from its inputs, like a robot whose sensors report its position and battery level.
If the system tracks, the strategy only sees the actions of the environment and has to keep the state up to date itself, like a controller that counts the push and pop operations of a FIFO to know its fill level.
Which of the two is applicable thus depends on whether the state can be observed in the real situation.

All encodings of a problem have the same verdict, which for one acts as a sanity check but furthermore lets one study how the form of a specification affects a tool.

\paragraph{Domains covered.}
The families cover \ovDomains domains, from hardware to games, and additionally contain patterns and stress tests.
In the following, we name a few representative families for each, in the order of the tables in \cref{app:ov-tables}, where some smaller domains share a table.

In \emph{hardware}, there are arbiters such as the AMBA bus arbiter~\cite{bloem2012gr1}, the power manager and the flash controller of OpenTitan~\cite{opentitan}, a scheduler for DRAM commands~\cite{jesd79} and a cache-coherence protocol~\cite{sorin2020primer}.
In \emph{robotics}, a robot collects items while a human walks around~\cite{wells2020probabilistic}, works at a conveyor belt next to a human~\cite{bansal2022satisficing}, or delivers coffee and mail in an office~\cite{toroicarte2018rm}, and several UAVs fight a wildfire~\cite{shaffer2018uav}.
\emph{Planning} contains domains in which actions may fail, for example the FOND-SAT collection~\cite{geffner2018fondsat}, the blocks world~\cite{bonassi2023icaps} and a car with flat tires~\cite{degiacomo2026online}, as well as Golog programs~\cite{degiacomo2026golog}.
\emph{Control} ranges from a railway interlocking~\cite{pachl2015railway} and the landing gear of an aircraft~\cite{boniol2014landing} to safety blocks for PLCs~\cite{plcopen}.
Among the \emph{medical devices and care} are a pacemaker~\cite{bostonsci2007pacemaker}, a hemodialysis machine~\cite{mashkoor2016hemo} and the emergency treatment of sepsis~\cite{levy2018sepsis}.
In \emph{traffic}, we model traffic lights~\cite{fhwa2008signal}, the exterior lights of a car~\cite{houdek2020els} and overtaking under German traffic rules~\cite{esterle2020traffic}.
The \emph{smart contracts} include a commit--reveal auction~\cite{solidity_blind}, hashed time-locked swaps~\cite{herlihy2018swaps} and disputes in optimistic rollups~\cite{kalodner2018arbitrum}.
For \emph{protocols and software}, there are the connection management of TCP~\cite{rfc9293}, a go-back-N sender~\cite{tanenbaum2011networks} and a readers--writer lock~\cite{courtois1971rw}.
The \emph{requirement documents and law} cover the flight guidance system of an aircraft~\cite{miller2003fgs}, the enforcement of the GDPR~\cite{hublet2023gdpr} and a contract on the sale of meat~\cite{parvizimosaed2022symboleo}.
\emph{Business processes, data and scheduling} are represented by the manufacturing of electric motors~\cite{degiacomo2024services}, a bidder in an online auction~\cite{felli2022arith} and a job shop~\cite{hanen1994jobshop}.
The \emph{games} are, among others, Nim~\cite{tabajara2019partitioning}, Chomp~\cite{gale1974chomp}, Pac-Man~\cite{degiacomo2023mimicking} and tasks from Minecraft~\cite{andreas2017sketches}.
Finally, the \emph{patterns and stress tests} contain the property patterns by Dwyer et al.~\cite{dwyer1999patterns}, the mission patterns for robots~\cite{menghi2021missions} and families that need a lot of memory or large automata.

\section{Validation}
\label{sec:ov-validation}
We used an AI agent to perform most of the modelling, in several interactive sessions.
Thus thorough validation is of utmost importance.
To ensure a benchmark indeed models the situations it claims to model, we took several measures.
Throughout the modelling, synthesis tools were in the loop: SemML~\cite{kretinsky2025semml,kretinsky2026semml2} and Strix~\cite{meyer2018strix} for \LTL, ltlfsynt~\cite{duretlutz2025ltlfsynt} for \LTLf, and our own prototype for \LTLfp and \PPLTLp decided the specifications as they were written, and their verdicts and controllers fed back into the models for sanity checks and debugging.

\paragraph{Expected verdicts.}
Almost every file comes with an expected verdict.
It comes from an explicit game solver on the arena
(every \LTLf arena setting, and the native \LTLfp families where the game is small enough), from a written argument (formula families, thresholds), or from agreeing synthesis tools.

\paragraph{Cross-checks between logics and encodings.}
Since the logics can be translated into each other, the redundancy of the collection serves as a check.
\LTLf specifications lift to \LTL (specifically, the obligation form~\cite{duretlutz2026note}).
From \LTL to \LTLfp, there are two separate ways.
The files of the collection are written with a table of common formula shapes: each conjunct, for example a response $\Alw(r \rightarrow \Ev g)$, is replaced by an equivalent formula in \LTLfp, \PPLTLp, or a mix of both.
Furthermore, we use the general translation from \LTL to \LTLfp~\cite{weinhuber2026infinite}, which does not rely on our table and thus serves as a cross-check for it.
Each translation must preserve the verdict, as must all encodings of an arena
problem, and re-created families are checked for equivalence with the published formulas.
Through this alone, we found several modelling errors and recorded them in a catalog of modelling pitfalls.

\paragraph{Validating the modelling.}
A right verdict does not show that a specification states the intended problem: it may admit a controller with completely unintended behaviour.
We therefore replayed the controllers obtained from the synthesis tools against scenarios that were written from the problem description beforehand.
This revealed loopholes in several specifications, for instance a robot that blocks a human's way home and thereby makes the environment violate its assumptions; all of them were repaired and checked again.
We will describe this review, and what it shows about modelling with an AI agent, in a separate paper.
Furthermore, a vacuity test checks that the system cannot realize the specification by falsifying the assumptions ($A \to \mathit{false}$ must be unrealizable).
For example, if the system could choose two moves of a robot at once, the environment could not update the robot's position correctly and would violate its assumptions.
We therefore only require a correct update if exactly one move is chosen.

\section{Using \dataset}
\label{sec:ov-guide}
This section guides through the steps from downloading the collection to the specifications one is interested in.

\begin{enumerate}
\item \emph{Getting the release.}
This report describes version~\syntzooversion{} of \dataset, which is available at \releaseurl.
The release is an archive of generators rather than of generated files, and it only needs Python~3.11 or newer.

\item \emph{Generating the specifications.}
After unpacking the archive, the first of the following commands generates all \ovFiles specifications, which takes a few minutes, and the second only the families whose path contains one of the given names.
{\small
\begin{verbatim}
python3 generate_all.py
python3 generate_all.py nim bus_arbiter
\end{verbatim}}
\noindent Every family is a directory of its own, and its specifications are written into the subdirectory \texttt{instances/} of that directory.
Generation is deterministic, so the same release always produces the same files.

\item \emph{Finding benchmarks.}
The tables in \cref{app:ov-tables} describe every family.
The script \texttt{search.py} (which needs PyYAML) returns the same information on the command line, i.e.\ the rows of these tables, together with the directories of a family and the command that generates it.
Families can be found by name, domain, type, logic, source or free text.
For example, the first of the following commands lists all robotics families that exist in \LTLf, one per line, and the second shows everything about the bus arbiter.
{\small
\begin{verbatim}
python3 search.py --category robotics --logic LTLf --short
python3 search.py --name bus_arbiter
\end{verbatim}}
\noindent Furthermore, the file \texttt{README.md} in the directory of each family documents its model, its formulas and its expected verdicts in detail.

\item \emph{Reading the files.}
The \LTL and \LTLf files are given in TLSF~v1.2~\cite{jacobs2016tlsf}, and they can be converted into plain formulae with syfco\footnote{\url{https://github.com/reactive-systems/syfco}}.
For \LTLfp and \PPLTLp, we use an extension of TLSF.
It is essentially the same format, but every assumption and guarantee is a Boolean combination of the prefix quantifiers \texttt{A}, \texttt{E}, \texttt{AE} and \texttt{EA} applied to an \LTLf or \PPLTL formula, where \PPLTL formulas use the past operators \texttt{Y}, \texttt{S}, \texttt{H} and \texttt{O}.
In addition, every file states in its header the source, the parameters, the command that generated it and the expected verdict (realizable, unrealizable or unknown), and it comments every signal and every assumption and guarantee.

\item \emph{Going beyond the default instances.}
The default instances are only a selection.
The generator \texttt{gen\_instances.py} of a family also builds further instances, for example a larger grid or more clients of an arbiter, and, for families modelled with an arena, lets one choose the encoding and which player tracks the arena (\cref{sec:ov-modelling}).
The parameters of a family are listed by \texttt{search.py} (step~3) and in detail by \texttt{gen\_instances.py -{}-help}.
For example, the following command, run in the directory of the bus arbiter, generates an instance with three masters and a latency bound of six steps, in which the environment tracks the arena.
{\small
\begin{verbatim}
python3 gen_instances.py --masters 3 --latency 6 --tracker env
\end{verbatim}}
\end{enumerate}

\section*{Use of AI}
The specifications were written by an AI agent with synthesis tools in the loop and validated as described in \cref{sec:ov-validation}.
This document, including the table of families in the appendix, was mostly compiled by an AI agent from the repository and its literature survey, and the agent checked every bibliography entry against publisher metadata.
However, we carefully reviewed it, leading to several clarifications and corrections.

\bibliographystyle{splncs04}
\bibliography{refs,refs_sources}

\appendix
\newgeometry{hmargin=2.2cm,vmargin=2.3cm}
\section{Tables of Benchmark Families}
\label{app:overview-families}
This appendix describes all families of \dataset. We first define the four types of families and then list the families by
domain.

\subsection{The Four Types of Families}
\label{app:ov-types}
The type of a family says how much of its formula comes from the source. From the first type to the last, our own share
grows.
\begin{description}
\item[Adopted.] The source gives the requirements or goals as formulas, or as a formal model that can be translated
  mechanically, such as a planning domain. Someone else would get essentially the same formulas from it, without
  modelling decisions of their own. We reproduce them and check them against the original instances where these are
  available. What we add are parameters, a missing environment model or map, or an optional opponent.
\item[Formalised.] The source specifies the problem precisely, as a requirement document, a standard, a case study, or
  the detailed task of a paper, but gives no temporal formulas for it. We write them requirement by requirement. Our
  share is the translation into a synthesis problem: discrete time, bounded counters for numbers, who ends the run,
  and parameters that scale the problem of the source.
\item[Inspired.] The source supplies a situation or its key mechanism, but not the synthesis problem. Either it leaves
  parts open, so that the choice of requirements, the environment model or the goal are ours, as for most
  datasheets, textbooks and design documents of a device or protocol. Or it studies a different problem, and we
  change it into a synthesis problem, for example by replacing a probabilistic environment with an adversarial one.
  Classic games without a published synthesis formulation are counted here too.
\item[Own.] The problem is our design, mostly patterns, stress tests and situations built to exercise features of
  synthesis; the cited works are background only.
\end{description}
Of the \ovFamilies families, \ovTypeAdopted are adopted, \ovTypeFormalised are formalised, \ovTypeInspired are inspired, and \ovTypeOwn are our own.

\subsection{The Families by Domain}
\label{app:ov-tables}
\Crefrange{tab:ov-hardware}{tab:ov-artificial} list every family by domain. For each family, they state what it
models and its origin, that is, what we took from the source and what we added or changed. ``Fixed'' names an error of
the source that we corrected, and ``Note'' an ambiguity or conflict in the source and how we treat it. The parameters
are the options of the generator; all arena families also take the encoding options (tracker, values, actions). In the
column ``Logics'', \LTLfp includes \PPLTLp and the mixed logic, and ``native'' marks the families that exist only in
\LTLfp. The column ``Type'' gives the type as defined in \cref{app:ov-types}.

\begin{ovtable}
\caption{Hardware (20 families)}\label{tab:ov-hardware}\\
\toprule
Name & Type & Logics & Source \\
\midrule
\endfirsthead
\multicolumn{4}{l}{\footnotesize\itshape Hardware, continued}\\
\toprule
Name & Type & Logics & Source \\
\midrule
\endhead
\bottomrule
\endlastfoot
\ovname{aes\_\allowbreak{}ctrl} & inspired & \LTL, \LTLf, \LTLfp & OpenTitan AES unit~\cite{opentitan} \\*[1pt]
\ovbody{Control FSM of a block-cipher core: it loads input blocks, stores results, requests entropy to reseed the masking PRNG and wipes its registers. \ovlabel{Origin} We took the data registers, the stall on an unread output, the reseeding and the register clearing from the OpenTitan unit. We added the requirements and the environment: software that writes and reads with bounded gaps, and an entropy source that answers within a latency. \ovlabel{Parameters} blocks, rounds, double buffering, reseed interval, entropy latency, write and read gaps, wipe, who ends the run (\LTLf{}).} \\
\addlinespace[7pt]
\ovname{alert\_\allowbreak{}escalation} & inspired & \LTL, \LTLf, \LTLfp & OpenTitan alert handler~\cite{opentitan} \\*[1pt]
\ovbody{Alert handler of a chip: peripherals raise alerts of several classes, which are accumulated, time out and escalate in timed phases; escalation receivers must be pinged and answer, or are declared dead. \ovlabel{Origin} We took the classes, thresholds, interrupt timeout, phases, lock and ping mechanism from OpenTitan. We simplified them to one escalation protocol with three phases, and the controller schedules the pings itself instead of a random generator. \ovlabel{Parameters} classes, thresholds, timeout, phases, lock, alerts, receivers, ping interval and timeout, dead receivers, who ends the run (\LTLf{}).} \\
\addlinespace[7pt]
\ovname{amba\_\allowbreak{}ahb} & adopted & \LTL, \LTLfp & SYNTCOMP~\cite{syntcomp_bench}; Jobstmann, PhD thesis 2007~\cite{jobstmann2007phd}; Bloem et al., JCSS 2012~\cite{bloem2012gr1} \\*[1pt]
\ovbody{The AMBA AHB arbiter: masters request the bus, lock it and issue bursts; the arbiter hands the bus over only when the current transfer is ready and its burst has ended. \ovlabel{Origin} We re-created the three SYNTCOMP versions (monolithic, decomposed into components, GR(1)), checked small instances for equivalence with the original files, and added bounds on the burst length and on the grant and release latencies. \ovlabel{Note} Under the standard reading of the file format, the GR(1) files are vacuous: the system can win by keeping its own monitor bit high, which breaks an environment assumption. We keep the original and add a strict reading that is not vacuous. \ovlabel{Parameters} version, masters, burst length, grant and release latency, unrealizable variant.} \\
\addlinespace[7pt]
\ovname{bus\_\allowbreak{}arbiter} & inspired & \LTL, \LTLf, \LTLfp & ARM AMBA 2 specification~\cite{amba2}; OpenTitan TL-UL~\cite{opentitan} \\*[1pt]
\ovbody{Bus arbiter for masters that issue burst transactions: a grant starts a burst, and a request is served when the last beat of its burst completes. \ovlabel{Origin} We took the arbitration scheme (requests and grants, bursts, wait states, retries) from the bus specifications. We added latency bounds, a priority policy, and an adversarial environment that decides when masters request and how long the slave stalls. \ovlabel{Parameters} masters, burst length, transactions and their rhythm, latency, waits, retries, policy, pipelining, safety as rules or goal, who ends the run (\LTLf{}).} \\
\addlinespace[7pt]
\ovname{cache\_\allowbreak{}coherence} & inspired & \LTL, \LTLfp & Nagarajan et al., Primer on Cache Coherence 2020~\cite{sorin2020primer} \\*[1pt]
\ovbody{Directory controller of an MSI or MESI cache-coherence protocol: it grants read and write requests of the caches, sends invalidations and downgrades, and keeps the single-writer / multiple-readers invariant while acknowledgements arrive late. \ovlabel{Origin} We took the two protocols and the invariant from the textbook. We reduced them to one cache line with one grant per step, and added the acknowledgement delay, bounded response, and a deliberately wrong reading of the exclusive state that breaks the invariant (unrealizable). \ovlabel{Parameters} protocol (MSI, MESI), caches, acknowledgement delay, reading of the E state, bounded or eventual response.} \\
\addlinespace[7pt]
\ovname{cdc\_\allowbreak{}handshake} & inspired & \LTL, \LTLfp & Cummings, SNUG 2008~\cite{cummings2008cdc}; Ginosar, IEEE Design \& Test 2011~\cite{ginosar2011meta} \\*[1pt]
\ovbody{Clock-domain crossing with a 4-phase request / acknowledge handshake through synchronizers of $n$ flip-flops. \ovlabel{Origin} We took the synchronizer and the handshake from two tutorials. We added the step model, in which the environment adversarially chooses the clock edges and how metastable values resolve. One flip-flop is not enough, two are. \ovlabel{Parameters} synchronizer stages.} \\
\addlinespace[7pt]
\ovname{dram\_\allowbreak{}scheduler} & inspired & \LTL, \LTLf, \LTLfp & JEDEC DDR4 standard~\cite{jesd79}; Jacob et al., Memory Systems 2008~\cite{jacob2008memory} \\*[1pt]
\ovbody{DRAM command scheduler: it opens and closes rows, reads and refreshes under the timing constraints of the DRAM and a read latency. \ovlabel{Origin} We took the commands and the timing parameters (tRCD, tRAS, tRP, tRFC, tREFI) from the standard, scaled to a few steps. We added the request pattern, the latency goal, per-bank refresh and power down. \ovlabel{Parameters} banks, rows, timing parameters, latency, requests and their rhythm, per-bank refresh, power down, who ends the run (\LTLf{}).} \\
\addlinespace[7pt]
\ovname{event\_\allowbreak{}arbiter} & own & \LTL, \LTLfp & own design; background: Maler et al., CAV 2007~\cite{maler2007mitl} \\*[1pt]
\ovbody{Arbiter for clients that signal requests by events (interrupt edges, doorbells) rather than holding a line: one grant serves all open requests of a client within a latency, and grants must not be spurious. \ovlabel{Origin} The problem is our own; only the bounded-response requirement is standard. It was built to separate synthesis tools on long chains of next operators. \ovlabel{Parameters} clients, latency, requests, spurious-grant rule, nested or flat form.} \\
\addlinespace[7pt]
\ovname{flash\_\allowbreak{}scheduler} & inspired & \LTL, \LTLf, \LTLfp & OpenTitan flash controller~\cite{opentitan} \\*[1pt]
\ovbody{Flash controller: it reads, programs and erases pages, must read the secret seed page before a deadline, and may suspend an erase. \ovlabel{Origin} We took the operations, the erase suspend and the priority of the hardware's seed reads from OpenTitan, and the rule ``erase before program'' from NOR flash in general. We added operation durations, software requests at adversarial times, and the deadlines. \ovlabel{Parameters} pages, erase and program durations, seed deadline, software requests and deadline, suspend, who ends the run (\LTLf{}).} \\
\addlinespace[7pt]
\ovname{generalized\_\allowbreak{}buffer} & adopted & \LTL, \LTLfp & SYNTCOMP~\cite{syntcomp_bench}; Bloem et al., DATE 2007~\cite{bloem2007date} \\*[1pt]
\ovbody{A buffer between senders and receivers with 4-phase handshakes and round-robin forwarding, in the version of SYNTCOMP and in the IBM version (GenBuf) with a FIFO. \ovlabel{Origin} We re-created the SYNTCOMP version (equivalence checked for the smallest instance) and transcribed the IBM version from the monitors in SYNTCOMP's 2014 circuit files. We added a FIFO that is modelled exactly, and response bounds. \ovlabel{Note} The SYNTCOMP version never forces the buffer to withdraw an acknowledgement, so it can silence a sender by holding it. We keep this, and a full handshake is an option. The IBM version is vacuous as a plain implication, so we use the strict semantics of GR(1). \ovlabel{Parameters} version, senders, receivers, FIFO, response bounds, handshake readings.} \\
\addlinespace[7pt]
\ovname{i2c\_\allowbreak{}eeprom} & inspired & \LTL, \LTLf, \LTLfp & NXP I2C specification~\cite{i2cspec} \\*[1pt]
\ovbody{An I2C host writes a page to a serial EEPROM and verifies it at byte level, although the chip does not answer during its write cycle and may stretch the clock. \ovlabel{Origin} We took the bus protocol from the I2C specification and the page buffer and write cycle from EEPROM datasheets. We added the task (write, then verify) and an adversarial chip that ends its write cycle within a bound. \ovlabel{Parameters} bytes, page size, write-cycle time, clock stretching, missing acknowledgements, who ends the run (\LTLf{}).} \\
\addlinespace[7pt]
\ovname{key\_\allowbreak{}combo} & inspired & \LTL, \LTLf, \LTLfp & OpenTitan system reset controller~\cite{opentitan} \\*[1pt]
\ovbody{Detector for reset key combinations: keys bounce, a combination must be held for a debounce window, and the detector then fires a reset pulse or latches a battery disable. \ovlabel{Origin} We took the detection timer, the precondition keys and the actions from OpenTitan. We added the requirements (react to every valid combination, to nothing else) and a user who presses keys adversarially. \ovlabel{Parameters} combinations, windows, precondition key, pulse length, who ends the run (\LTLf{}).} \\
\addlinespace[7pt]
\ovname{lc\_\allowbreak{}provisioning} & inspired & \LTLf & OpenTitan life-cycle controller~\cite{opentitan} \\*[1pt]
\ovbody{A manufacturing test floor drives a chip through its life-cycle states (raw, test unlocked or locked, development, production, return, scrap). \ovlabel{Origin} We took the states, the transition matrix and the counter of transition attempts from OpenTitan. We turned the setting around: the system is the test floor, and the environment lets attempts fail and finds defects. \ovlabel{Parameters} test stages, counter limit, failures, defects, returns, who ends the run.} \\
\addlinespace[7pt]
\ovname{load\_\allowbreak{}balancer} & adopted & \LTL, \LTLfp & SYNTCOMP~\cite{syntcomp_bench}; Ehlers, TACAS 2011~\cite{ehlers2011unbeast} \\*[1pt]
\ovbody{Clients submit jobs, and a load balancer dispatches them to a server that reports when it is idle. \ovlabel{Origin} We re-created the SYNTCOMP instances, including the unrealizable ones, and checked them for equivalence for up to seven clients. We added variants with bounded dispatch times and bounded idle and busy phases. \ovlabel{Note} In the original, the system can answer a request of client 0 with a grant in the same step, which breaks an assumption on the environment. Requests of client 0 therefore never constrain it. We keep this; our time bounds concern the other clients. \ovlabel{Parameters} clients, dispatch bound, idle bound, busy rule, clash variant.} \\
\addlinespace[7pt]
\ovname{noc\_\allowbreak{}credit\_\allowbreak{}link} & inspired & \LTL, \LTLfp & Dally and Towles, Interconnection Networks 2004~\cite{dally2004noc} \\*[1pt]
\ovbody{A network-on-chip link with credit-based flow control: virtual channels send data only with credits, which return after a delay. \ovlabel{Origin} We took the flow-control scheme from the textbook. We added a latency bound for every waiting packet, so that realizability depends on the number of credits and channels and on the delay. \ovlabel{Parameters} virtual channels, credits per channel, credit delay, latency, credit model, form.} \\
\addlinespace[7pt]
\ovname{power\_\allowbreak{}manager} & inspired & \LTL, \LTLf, \LTLfp & OpenTitan power manager~\cite{opentitan} \\*[1pt]
\ovbody{Power manager of a chip: a boot chain with acknowledged handshakes, low-power entry with abort and fall-through checks, wakeups, resets and the ROM check. \ovlabel{Origin} We took the boot and sleep sequences and their checks from OpenTitan. We merged its two state machines into one sequencer, reduced every interaction with another block to one handshake, and let the environment choose delays, wakeups and resets. \ovlabel{Parameters} sleep requests and mode, acknowledgement and wake latency, non-volatile operations, resets, ROM failure, deepening, who ends the run (\LTLf{}).} \\
\addlinespace[7pt]
\ovname{rv\_\allowbreak{}plic} & formalised & \LTL, \LTLfp & RISC-V PLIC specification~\cite{riscvplic} \\*[1pt]
\ovbody{RISC-V platform-level interrupt controller: interrupt sources with priorities and thresholds, which processor cores (harts) claim and complete. \ovlabel{Origin} We modelled the claim, completion, priority and notification rules of the specification. We added the environment (level-triggered lines, cores that eventually claim and complete) and options for ties and liveness. \ovlabel{Parameters} priorities, threshold, harts, tie breaking, liveness, ID encoding.} \\
\addlinespace[7pt]
\ovname{stream\_\allowbreak{}fifo} & inspired & \LTL, \LTLf, \LTLfp & ARM AXI4-Stream~\cite{axistream} \\*[1pt]
\ovbody{Streaming FIFO between a producer and a consumer: once a packet has started, it must be sent without a gap. \ovlabel{Origin} We combined the valid / ready handshake of AXI4-Stream with the rule of Ethernet senders that a started frame must not run dry. We added bounds on the gaps of the producer and the stalls of the consumer. \ovlabel{Parameters} depth, items, packet length, source gaps, sink stalls, acceptance bound, who ends the run (\LTLf{}).} \\
\addlinespace[7pt]
\ovname{syntcomp\_\allowbreak{}arbiters} & adopted & \LTL, \LTLfp & SYNTCOMP~\cite{syntcomp_bench}; Jacobs et al., STTT 2024~\cite{jacobs2024syntcomp}; Cimatti et al., FMCAD 2020~\cite{cimatti2020ltlebr} \\*[1pt]
\ovbody{The arbiters of SYNTCOMP: simple, full (no spurious grants), prioritized, round robin, and versions with log-encoded clients. \ovlabel{Origin} We re-created the original instances, including the unrealizable ones, and checked them for equivalence. We added bounded latency, bursts of fixed length, bounded priority and a stricter request protocol. \ovlabel{Note} In the log-encoded arbiters, the rule that holds a grant compares only some of the grant bits. We keep this quirk by default and offer the full comparison as an option. \ovlabel{Parameters} kind, clients, latency, burst, priority, master burst, withdrawal, clash.} \\
\addlinespace[7pt]
\ovname{window\_\allowbreak{}watchdog} & inspired & \LTL, \LTLf, \LTLfp & OpenTitan always-on timer~\cite{opentitan}; STM32 reference manual~\cite{stm32wwdg} \\*[1pt]
\ovbody{Firmware services a window watchdog: it must do so neither too early nor too late, while it executes uninterruptible work units. \ovlabel{Origin} We took the two thresholds from OpenTitan and the window from STM32. The system is the firmware, not the watchdog; we added the work units and adversarial interrupts that occupy the processor. \ovlabel{Parameters} window bounds, work units and length, interrupt length and gap, early warning, who ends the run (\LTLf{}).} \\
\end{ovtable}

\begin{ovtable}
\caption{Robotics (18 families)}\label{tab:ov-robotics}\\
\toprule
Name & Type & Logics & Source \\
\midrule
\endfirsthead
\multicolumn{4}{l}{\footnotesize\itshape Robotics, continued}\\
\toprule
Name & Type & Logics & Source \\
\midrule
\endhead
\bottomrule
\endlastfoot
\ovname{agv\_\allowbreak{}warehouse} & inspired & \LTL, \LTLf, \LTLfp & Yin et al., ICRA 2026~\cite{yin2026agv} \\*[1pt]
\ovbody{An automated vehicle delivers goods in a network of warehouses with a battery, charging stations and blocked warehouses, while a human operator may redirect its moves. \ovlabel{Origin} We took the scenario and the task from the paper. Its vehicle suffers from random noise and from redirections without a known probability; we kept only the redirections, as an adversary with a budget, and made the battery a bounded counter. We added the map generator and a variant in which jobs are dispatched and cancelled at run time. \ovlabel{Parameters} map size, battery, chargers, obstacles, redirections, docks, task (reach, jobs, orders), who ends the run (\LTLf{}).} \\
\addlinespace[7pt]
\ovname{arch\_\allowbreak{}building} & adopted & \LTLf & He et al., ICRA 2019~\cite{he2019efficient} \\*[1pt]
\ovbody{A robot arm builds an arch of two pillars and a top from objects in storage, while a human moves objects in between. \ovlabel{Origin} We took the task formula, the kinds of actions and the limit on human moves from the paper. The paper does not list its domain, so we added the geometry, the physical preconditions and the alternation of robot and human. \ovlabel{Parameters} pillar height, storage slots, human moves, task.} \\
\addlinespace[7pt]
\ovname{cleaning\_\allowbreak{}duties\_\allowbreak{}rights} & adopted & \LTL, \LTLf, \LTLfp & Zhu and De Giacomo, KR 2022~\cite{zhu2022duties} \\*[1pt]
\ovbody{A cleaning robot on a circular hallway must clean rooms (its duties) while it always keeps the possibility to recharge (its right). \ovlabel{Origin} We took the running example of the paper. We reduced its two-level synthesis problem to a plain one: an environment input decides at any time that the robot exercises its right. We added the layout and the battery values. \ovlabel{Parameters} hallway length, station, rooms, battery, charging rate, right on or off.} \\
\addlinespace[7pt]
\ovname{cocktail\_\allowbreak{}party} & formalised & \LTL, \LTLf, \LTLfp & De Giacomo et al., ICAPS 2019~\cite{degiacomo2019bolts} \\*[1pt]
\ovbody{A service robot brings every guest one drink and one snack, one item at a time, and no alcohol to minors. \ovlabel{Origin} We took the task from the paper and the map and actions from the authors' code. The paper learns a policy and does not print the formula, so the formula is ours. We let the environment decide who is a minor and added a variant in which guests order at adversarial times. \ovlabel{Parameters} guests, minors, drinks, orders and when they come, slips, crowd, who ends the run (\LTLf{}).} \\
\addlinespace[7pt]
\ovname{conveyor\_\allowbreak{}belt} & inspired & \LTL, \LTLf, \LTLfp & Bansal et al., AAAI 2022~\cite{bansal2022satisficing} \\*[1pt]
\ovbody{A robot grasps blocks from a moving conveyor belt while a human on the other side also grasps blocks; their arms must not interfere. \ovlabel{Origin} We took the belt, the two arms and their movement rules from the paper and the authors' generator. The paper's goal is a discounted sum of rewards, which \LTLf{} cannot express; we replaced it by counters (grasp $N$ blocks, drop at most $F$) and added a bound on the human's moves. \ovlabel{Parameters} belt size, blocks, grasps, drops, human grasps and moves, speed, orders, who ends the run (\LTLf{}).} \\
\addlinespace[7pt]
\ovname{gridworld\_\allowbreak{}human} & inspired & \LTL, \LTLf, \LTLfp & Wells et al., GandALF 2020~\cite{wells2020probabilistic}; Bansal et al., AAAI 2022~\cite{bansal2022satisficing} \\*[1pt]
\ovbody{A robot collects items on a grid, for example in a grocery store with shelves, while a human walks around; collisions are forbidden. \ovlabel{Origin} We took the task (visit all items, avoid collisions) from the papers. Their models are probabilistic or quantitative; our human moves adversarially. We added the layouts and a variant in which the human asks for items at run time. \ovlabel{Parameters} width, height, items, human moves, layout, task, requests, who ends the run (\LTLf{}).} \\
\addlinespace[7pt]
\ovname{human\_\allowbreak{}handover} & inspired & \LTL, \LTLfp & Li et al., TACAS 2014~\cite{li2014handover} \\*[1pt]
\ovbody{Hand-over between an autonomous controller and a human driver, who must be warned in time before taking over, and only when it is necessary. \ovlabel{Origin} We took the requirement (warn $T$ steps before the hand-over) from the paper and replaced its driving model by a small abstraction in which hazards are announced $L$ steps ahead. \ovlabel{Parameters} advisory time $T$, announcement time $L$.} \\
\addlinespace[7pt]
\ovname{interruptible\_\allowbreak{}transport} & own & \LTL, \LTLf, \LTLfp & own design \\*[1pt]
\ovbody{A robot carries items along a corridor while the environment presses an emergency stop, humans enter the corridor and the shift ends. \ovlabel{Origin} Our own design, built to combine safety-critical triggers: emergency stop, rules that hold only in a context, and preemption. \ovlabel{Parameters} corridor length, items, emergency stops and release bound, human, speed rule, faults, who ends the run (\LTLf{}).} \\
\addlinespace[7pt]
\ovname{mars\_\allowbreak{}shelter} & adopted & \LTL, \LTLf, \LTLfp & De Giacomo et al., KR 2021~\cite{degiacomo2021stop} \\*[1pt]
\ovbody{Two robots in a Mars shelter, the running examples of synthesis with mandatory stop actions: one cleans the shelter and leaves, the other escapes before the air supply fails. \ovlabel{Origin} We took both formulas from the paper and made the delay of the outage a parameter. The \LTL{} version keeps the paper's mandatory stop; the \LTLf{} version has the plain finite-trace semantics. \ovlabel{Fixed} The paper's frame axioms (``waiting changes nothing'') contradict its other assumptions: the outage that follows two steps after the airlock opens, and the emergency core that comes on again and again. So the agent could falsify the assumptions and win vacuously. In our version, these two facts are exempt from the frame axioms. \ovlabel{Parameters} example, outage delay, safety, liveness readings.} \\
\addlinespace[7pt]
\ovname{nemo\_\allowbreak{}resupply} & adopted & \LTL, \LTLfp & De Giacomo et al., IJCAI 2021~\cite{degiacomo2021gr1} \\*[1pt]
\ovbody{A robot searches for Nemo and films it, or resupplies workstations; the task is an \LTLf{} formula, and the environment satisfies a GR(1) fairness assumption. \ovlabel{Origin} We re-created the formulas from the authors' files and scripts. We added arena versions, recurring tasks, and a Nemo that may evade the robot. \ovlabel{Parameters} scenario, size $n$, goal, GR(1) assumption on or off.} \\
\addlinespace[7pt]
\ovname{office\_\allowbreak{}robot\_\allowbreak{}timing} & adopted & \LTL, \LTLfp & Heim and Dimitrova, TACAS 2023~\cite{heim2023bounds} \\*[1pt]
\ovbody{An office robot cleans offices, charges and makes coffee under many timing bounds (durations, periods, night, deliveries). \ovlabel{Origin} The original files are not published, so we wrote the formulas down again from the paper's appendix. The paper's bounds (up to 21600 steps) are available; the default instances use small bounds around the threshold of realizability. We added that coffee is made only on request and before it is delivered, and options that limit the presence of humans. \ovlabel{Note} In the coffee task with charging, no formula of the paper demands a first charge, so a robot that never charges is correct. We keep this for the paper's bounds and offer a variant that demands the first charge. \ovlabel{Parameters} task, offices, rooms, durations and periods of each task, night.} \\
\addlinespace[7pt]
\ovname{office\_\allowbreak{}world} & formalised & \LTL, \LTLf, \LTLfp & Toro Icarte et al., ICML 2018~\cite{toroicarte2018rm}; Camacho et al., IJCAI 2019~\cite{camacho2019ltl} \\*[1pt]
\ovbody{The office world of reward machines, a $12\times 9$ grid of rooms with coffee, mail and plants: deliver and patrol without stepping on plants. \ovlabel{Origin} We took the map and the four tasks from the authors' code and translated the reward machines into formulas. The original is a learning problem for a single agent; we added an adversary that makes moves slip, and a person who orders coffee and mail at run time. \ovlabel{Parameters} task, orders and when they come, drive model, slips, crowd, who ends the run (\LTLf{}).} \\
\addlinespace[7pt]
\ovname{pick\_\allowbreak{}place\_\allowbreak{}human} & adopted & \LTL, \LTLf, \LTLfp & Muvvala and Lahijanian, arXiv 2024~\cite{muvvala2024admissibility} \\*[1pt]
\ovbody{A robot dries a box and places boxes at targets, while a human moves boxes within regions, possibly out of reach. \ovlabel{Origin} We took the locations, the regions and the task formula from the paper. There, no winning strategy exists, since the human can always intervene; we limited the interventions by a budget, which gives a threshold. We abstracted the arm motion and added a variant in which the human asks for boxes. \ovlabel{Parameters} interventions, task, reach, drying, requests, who ends the run (\LTLf{}).} \\
\addlinespace[7pt]
\ovname{quiescent\_\allowbreak{}service} & inspired & \LTLfp (native) & Aminof et al., IJCAI 2025~\cite{aminof2025ltlfplus}; Menghi et al., TSE 2021~\cite{menghi2021missions}; Toro Icarte et al., ICML 2018~\cite{toroicarte2018rm} \\*[1pt]
\ovbody{A service robot receives tasks forever and must infinitely often reach a moment at which all requested tasks are done and it is idle. \ovlabel{Origin} We recombined three sources: the logic, the mission patterns as tasks, and the office world and grid maps as worlds. We added the request handshake, the idle signal and the deadlines. \ovlabel{Parameters} world, tasks, deadline, request handshake.} \\
\addlinespace[7pt]
\ovname{service\_\allowbreak{}requests} & own & \LTL, \LTLf, \LTLfp & own design \\*[1pt]
\ovbody{A service robot on a corridor or grid serves requests that stations raise at adversarial times, with priorities and an explicit shutdown. \ovlabel{Origin} Our own design, a testbed for reactive patterns. It generalizes the delivery robots of the planning and learning literature from fixed tasks to requests at run time. \ovlabel{Parameters} stations, corridor length and width, when requests are heard, response bound, priorities, calls, routes, crowd, who ends the run (\LTLf{}).} \\
\addlinespace[7pt]
\ovname{smart\_\allowbreak{}home} & adopted & \LTL, \LTLfp & Spectra student projects~\cite{spectraspecs} \\*[1pt]
\ovbody{A smart home with a baby monitor and a burglar alarm: lights, door lock and alarms react to the positions of parent, baby and thief. \ovlabel{Origin} We modelled the student specification again as an arena, with one parent and without the camera and the night mode, and added a bound on the reaction time. \ovlabel{Note} The source assumes that the alarms are raised infinitely often. In its GR(1) semantics this restricts only the environment. Read as a plain implication, a system that never raises an alarm breaks the assumption and wins vacuously. We therefore dropped it and keep it as an option. \ovlabel{Parameters} reaction bound, thief, door rule, liveness reading.} \\
\addlinespace[7pt]
\ovname{triggered\_\allowbreak{}missions} & inspired & \LTLfp (native) & De Giacomo et al., arXiv 2026~\cite{degiacomo2026obligations}; Menghi et al., TSE 2021~\cite{menghi2021missions}; Toro Icarte et al., ICML 2018~\cite{toroicarte2018rm} \\*[1pt]
\ovbody{A robot on a grid serves missions that the environment triggers: if a trigger ever occurs, the robot must accomplish the mission that belongs to it. \ovlabel{Origin} We recombined three sources: the shape of the formula, the mission patterns as goals, and the office world and grid maps as worlds. We added the triggers, deadlines and exclusive triggers. \ovlabel{Parameters} world (office world, maps up to $192\times 192$), missions, mode, deadline, exclusive triggers.} \\
\addlinespace[7pt]
\ovname{wildfire\_\allowbreak{}uavs} & adopted & \LTL, \LTLf, \LTLfp & Shaffer et al., IEEE Access 2018~\cite{shaffer2018uav} \\*[1pt]
\ovbody{UAVs with water tanks fight a spreading fire on a grid and must keep it from the protected edge, refilling at the base. \ovlabel{Origin} We took the task and the rules for dropping and refilling water from the paper. We added the grid and a simple spread model in which an adversarial environment chooses the next burning cell every $k$ steps. The allocation of the UAVs, which the paper computes separately, is left to the synthesised strategy. \ovlabel{Parameters} grid, UAVs, water capacity, spread interval, wind, initial fires.} \\
\end{ovtable}

\begin{ovtable}
\caption{Planning (9 families)}\label{tab:ov-planning}\\
\toprule
Name & Type & Logics & Source \\
\midrule
\endfirsthead
\multicolumn{4}{l}{\footnotesize\itshape Planning, continued}\\
\toprule
Name & Type & Logics & Source \\
\midrule
\endhead
\bottomrule
\endlastfoot
\ovname{blocksworld\_\allowbreak{}sequence} & adopted & \LTL, \LTLf, \LTLfp & De Giacomo et al., arXiv 2022~\cite{degiacomo2022ppltlarxiv}; Bonassi et al., ICAPS 2023~\cite{bonassi2023icaps} \\*[1pt]
\ovbody{Blocks world in which a sequence of configurations must be reached in order, with deterministic actions or with actions that may drop the block. \ovlabel{Origin} We took the planning domains, the initial state and the goals from the papers and their repository. The environment decides adversarially whether an action fails, up to a budget. \ovlabel{Fixed} An index in the paper's \LTLf{} goal is wrong and contradicts the pure-past formula next to it; we follow the pure-past formula. \ovlabel{Parameters} domain, blocks, goal kind, sequence length, towers, failure budget.} \\
\addlinespace[7pt]
\ovname{elevator} & adopted & \LTL, \LTLf, \LTLfp & SYNTCOMP~\cite{syntcomp_bench}; Bloem et al., JCSS 2012~\cite{bloem2012gr1}; De Giacomo et al., arXiv 2022~\cite{degiacomo2022ppltlarxiv} \\*[1pt]
\ovbody{An elevator serves passengers: as a planning problem with known passengers, or as a controller that answers calls. \ovlabel{Origin} In \LTLf{}, we took the planning domain and the goal from the paper and added calls at adversarial times, door rules and a fire alarm. In \LTL{}, we re-created the five lifts of SYNTCOMP and added bounds on service and door times and a fire recall. \ovlabel{Fixed} The paper's number of floors is off by one (the destination of the last passenger does not exist); we use one floor more. \ovlabel{Note} One of the SYNTCOMP lifts allows only one direction of movement per floor, a known bug of the original; we reproduce it as its own version. \ovlabel{Parameters} passengers or floors, task, cabin, response bound, fire recall, who ends the run (\LTLf{}).} \\
\addlinespace[7pt]
\ovname{fond\_\allowbreak{}sat\_\allowbreak{}domains} & adopted & \LTL, \LTLf, \LTLfp & Geffner and Geffner, ICAPS 2018~\cite{geffner2018fondsat} \\*[1pt]
\ovbody{Thirteen planning domains with nondeterministic actions (FOND) and their problems, read as synthesis: the environment chooses the outcomes. \ovlabel{Origin} We took the domains and problems unchanged from the authors' repository. We added temporal goals (reach, reach in order, reach and keep) and a budget for failing actions. \ovlabel{Note} The first Zenotravel problem is trivial, since its goal holds initially; we use the second one. \ovlabel{Parameters} domain, problem, goal template, failure budget.} \\
\addlinespace[7pt]
\ovname{goal\_\allowbreak{}under\_\allowbreak{}fairness} & inspired & \LTLfp (native) & Geffner and Geffner, ICAPS 2018~\cite{geffner2018fondsat}; Cimatti et al., AIJ 2003~\cite{cimatti2008fond}; De Giacomo et al., KR 2026~\cite{degiacomo2026online} \\*[1pt]
\ovbody{Planning with fair nondeterministic actions (strong cyclic planning) in which the goal is an \LTLf{} formula: an action that is tried infinitely often has each of its outcomes infinitely often. \ovlabel{Origin} We took the domains from the FOND-SAT collection and the tireworld problem. We added the formulation in \LTLfp{}, fairness as an explicit assumption, and variants in which some actions are not fair. \ovlabel{Parameters} source, domain, problem, goal template, locations, tour length, fair, adversarial or partly unfair outcomes.} \\
\addlinespace[7pt]
\ovname{golog\_\allowbreak{}programs} & adopted & \LTLf & De Giacomo et al., KR 2026~\cite{degiacomo2026golog}; Hofmann and Claßen, AAAI 2025~\cite{hofmann2025golog} \\*[1pt]
\ovbody{A Golog program restricts what an agent may do (blocks world, warehouse robot, dishwasher robot); the agent must complete the program although actions may fail. \ovlabel{Origin} We re-created the programs and checked that they are identical to the published files. We wrote the domains as arenas and added a variant without a program for comparison. \ovlabel{Note} Paper and published domain disagree on a failed unstack (the block stays, or falls on the table); we follow the domain file. \ovlabel{Parameters} domain, size, rooms, dishes, program type.} \\
\addlinespace[7pt]
\ovname{robot\_\allowbreak{}coffee} & adopted & \LTL, \LTLf, \LTLfp & Bonassi et al., ECAI 2023~\cite{bonassi2023ecai} \\*[1pt]
\ovbody{A robot prepares coffee in a kitchen and brings it to offices; putting the coffee down may fail. \ovlabel{Origin} We took the planning domain and the four types of goals from the paper. The paper does not specify its larger instances, so we added the layout (a ring of offices) and the choice of forbidden moves. \ovlabel{Parameters} topology, offices, goal, failure budget.} \\
\addlinespace[7pt]
\ovname{rovers\_\allowbreak{}fond} & adopted & \LTL, \LTLf, \LTLfp & Bonassi et al., ECAI 2023~\cite{bonassi2023ecai} \\*[1pt]
\ovbody{A Mars rover navigates, takes samples and images and communicates them, where sampling, imaging and communication may fail. \ovlabel{Origin} We took the domain, the problems and the goal templates from the paper and its repository, and added a budget for failures. \ovlabel{Parameters} problem, goal template, goals, failure budget.} \\
\addlinespace[7pt]
\ovname{rths\_\allowbreak{}letter\_\allowbreak{}goals} & adopted & \LTLf & Middleton et al., IJCAI 2022~\cite{middleton2022rths} \\*[1pt]
\ovbody{Grid maps on which letters mark cells; a robot must satisfy an \LTLf{} goal over the letters. \ovlabel{Origin} We took the five goals unchanged from the paper. The original maps ($512\times 512$) are too large, so we generate small maps of the same kind. The original is a search problem without an opponent; we added moves that slip, which turns it into a game. \ovlabel{Parameters} goal, rooms, room size, map, cells per letter, slips.} \\
\addlinespace[7pt]
\ovname{tireworld} & adopted & \LTLf & De Giacomo et al., KR 2026~\cite{degiacomo2026online} \\*[1pt]
\ovbody{A car tours locations in a fixed order; a move may flatten a tire, which must be changed before the next move. \ovlabel{Origin} We took the domain and the goal from the authors' files. The papers add many goals one after the other; here, each file is one goal. We added a budget for flat tires. \ovlabel{Parameters} locations, tour length, flat-tire budget.} \\
\end{ovtable}

\begin{ovtable}
\caption{Control (10 families)}\label{tab:ov-control}\\
\toprule
Name & Type & Logics & Source \\
\midrule
\endfirsthead
\multicolumn{4}{l}{\footnotesize\itshape Control, continued}\\
\toprule
Name & Type & Logics & Source \\
\midrule
\endhead
\bottomrule
\endlastfoot
\ovname{ertms\_\allowbreak{}hybrid\_\allowbreak{}l3} & formalised & \LTL, \LTLf, \LTLfp & EEIG, Hybrid ERTMS/ETCS Level 3 Principles 2017~\cite{eeig2017ertms}; Hoang et al., ABZ 2018~\cite{hoang2018ertms}; Arcaini et al., ABZ 2018~\cite{arcaini2018ertms} \\*[1pt]
\ovbody{State machine of the virtual track sections in Hybrid ERTMS/ETCS Level 3: each section is free, occupied, ambiguous or unknown, depending on train positions, train integrity and timers. \ovlabel{Origin} We modelled a subset of the transition table of the principles document, for one train of at most two sections. We abstracted position reports and timers to Boolean inputs and update all sections at once. \ovlabel{Note} The published table is nondeterministic: two pairs of rules can apply at the same time without a priority, as earlier models found. The literal reading is kept as an unrealizable instance, the resolutions are options. \ovlabel{Parameters} track sections, virtual sections, priority reading, who ends the run (\LTLf{}).} \\
\addlinespace[7pt]
\ovname{irrigation} & adopted & \LTL, \LTLfp & Spectra student projects~\cite{spectraspecs} \\*[1pt]
\ovbody{Soil-moisture irrigation: the controller sets the flow of water against rain, heat and noise and keeps the moisture in a band, with alerts. \ovlabel{Origin} We modelled the automatic mode of the student specification again as an arena with smaller ranges. We added a fairness assumption on cool days; the manual and scheduled modes are left out. \ovlabel{Parameters} moisture range and band, flow, rain, start, cooling fairness.} \\
\addlinespace[7pt]
\ovname{landing\_\allowbreak{}gear} & formalised & \LTL, \LTLfp & Boniol and Wiels, ABZ 2014~\cite{boniol2014landing} \\*[1pt]
\ovbody{Landing gear of an aircraft: doors and gears of several sets move in timed manoeuvres commanded by valves, when the pilot moves the handle. \ovlabel{Origin} We took the requirements for the normal mode from the case study. We added a discrete plant, in which the environment chooses within bounds how long a door or gear needs, and a deadline in steps. Failures and the emergency mode are left out. \ovlabel{Parameters} landing sets, door and gear durations, form.} \\
\addlinespace[7pt]
\ovname{plc\_\allowbreak{}gxw} & adopted & \LTL, \LTLfp & Cheng et al., CAV 2016~\cite{cheng2016gxw} \\*[1pt]
\ovbody{An automatic sliding door controlled by a PLC, and random specifications of the same form (GXW). \ovlabel{Origin} We took the seven requirements of the door from the paper; its industrial scenarios are not published. We added timer variants and random specifications. \ovlabel{Note} The requirements have no model of the door and never demand that it closes, so a controller may leave it open forever. We added a version with a plant and the duty to close. \ovlabel{Parameters} scenario, timer, person, window, inputs, outputs, formulas, seed.} \\
\addlinespace[7pt]
\ovname{plcopen\_\allowbreak{}safety} & formalised & \LTL, \LTLf, \LTLfp & PLCopen Safety specification~\cite{plcopen} \\*[1pt]
\ovbody{Safety function blocks of a machine cell: emergency stop, guard door, two-hand control and monitoring of the contactor. \ovlabel{Origin} We took the four function blocks and their states from the standard, as documented in a vendor's library. We combined them to one machine cell and added the model of the contactor, the timing in ticks and an availability requirement. \ovlabel{Parameters} two-hand type, guard, discrepancy time, monitoring and response time, availability, form, who ends the run (\LTLf{}).} \\
\addlinespace[7pt]
\ovname{railway\_\allowbreak{}crossing} & adopted & \LTL, \LTLfp & Heim and Dimitrova, TACAS 2023~\cite{heim2023bounds} \\*[1pt]
\ovbody{Level crossings with slow gates: each gate must close before a train arrives and open after it has passed. \ovlabel{Origin} The original files are not published, so we formalized the problem again after the formulas in the paper's appendix. The gate and the two duties of the controller are the paper's, with gate times as parameters. In the paper, one train arrives at a known time; we added an approach signal and trains that come again and again (a single train remains an option). \ovlabel{Parameters} crossings, gate time, warning, entry and crossing times, headway, reopening.} \\
\addlinespace[7pt]
\ovname{railway\_\allowbreak{}interlocking} & inspired & \LTL, \LTLf, \LTLfp & Pachl, Railway Signalling Principles 2021~\cite{pachl2015railway} \\*[1pt]
\ovbody{Interlocking of a passing loop on a single-track line, where trains of opposite directions cross: routes, points and signals. \ovlabel{Origin} We took the principles of route-based interlocking (route locking, sequential release, no conflicting routes) from the textbook. We added the concrete track layout, trains that arrive adversarially, and the goal that every train gets through. \ovlabel{Parameters} trains per direction, headway, jams, interlocking rules, admission, who ends the run (\LTLf{}).} \\
\addlinespace[7pt]
\ovname{startup\_\allowbreak{}phases} & inspired & \LTL, \LTLfp & Cimatti et al., TACAS 2020~\cite{cimatti2020startup} \\*[1pt]
\ovbody{Interacting components start up: each advances through phases within time windows, and some phases must wait for other components. \ovlabel{Origin} We took the kind of requirement (phases, windows, conditions between components) from the paper, whose own random benchmarks we do not reproduce. We added a seeded generator and faults that reset a component, after which it starts again. \ovlabel{Parameters} components, phases, seed, slack, fault gap.} \\
\addlinespace[7pt]
\ovname{tank\_\allowbreak{}dosing} & inspired & \LTL, \LTLfp & Wu et al., FMCAD 2019~\cite{wu2019shield} \\*[1pt]
\ovbody{Water tanks whose level must stay in range although consumption comes in bursts, optionally with a shared dosing pump. \ovlabel{Origin} We took the rules that a valve stays in its position for some steps at low and high levels, and a rule for dosing, from the paper. The paper builds shields over real-valued signals; we added a discrete tank and an adversarial consumer. \ovlabel{Parameters} tanks, capacity, hold time, consumption and bursts, recovery, inflow, band, dosing.} \\
\addlinespace[7pt]
\ovname{washing\_\allowbreak{}cycles} & adopted & \LTL, \LTLfp & SYNTCOMP~\cite{syntcomp_bench} \\*[1pt]
\ovbody{Washing cycles: after a push of a button, a tank fills and empties in given time windows, and the tanks on one pipe must not all fill at once. \ovlabel{Origin} SYNTCOMP has this family only as circuits; we transcribed the expressions from which they were generated into formulas. \ovlabel{Note} The original allows emptying a tank that was never filled. We keep this by default and added a variant that forbids it. \ovlabel{Parameters} tanks, delay, tanks per pipe, groups, emptying only after filling.} \\
\end{ovtable}

\begin{ovtable}
\caption{Medical devices and care (5 families)}\label{tab:ov-medical}\\
\toprule
Name & Type & Logics & Source \\
\midrule
\endfirsthead
\multicolumn{4}{l}{\footnotesize\itshape Medical devices and care, continued}\\
\toprule
Name & Type & Logics & Source \\
\midrule
\endhead
\bottomrule
\endlastfoot
\ovname{hemodialysis} & formalised & \LTL, \LTLf, \LTLfp & Mashkoor, ABZ 2016~\cite{mashkoor2016hemo} \\*[1pt]
\ovbody{Control software of a hemodialysis machine: the phases of a treatment, the blood pump, and the reactions to abnormal pressure, flow and blood values. \ovlabel{Origin} We modelled about thirty of the case study's requirements one by one. Each sensor is abstracted to one Boolean anomaly signal, which the environment raises adversarially, and one step is one second. Requirements on numeric flow rates are left out. \ovlabel{Parameters} alarm channels, reaction window, dose, connection time, hold times, nurse behaviour.} \\
\addlinespace[7pt]
\ovname{infusion\_\allowbreak{}pump} & formalised & \LTL, \LTLfp & Arney et al., Generic PCA pump 2009~\cite{arney2009gpca} \\*[1pt]
\ovbody{Patient-controlled infusion pump: basal infusion, extra doses with a lockout interval, and stop and alarm on hazards. \ovlabel{Origin} We took the requirements on doses, hazards and alarms from the project's public requirement document. We merged all alarm conditions into one hazard signal, discretised time and limit the dose by a lockout interval. We also added a variant in which a dose must not be interrupted, which conflicts with the stop on a hazard. \ovlabel{Parameters} dose length, lockout, response, stop and alarm delays, form.} \\
\addlinespace[7pt]
\ovname{pacemaker} & formalised & \LTL, \LTLfp & Boston Scientific specification 2007~\cite{bostonsci2007pacemaker}; Jiang et al., TACAS 2012~\cite{jiang2012pacemaker} \\*[1pt]
\ovbody{Dual-chamber pacemaker: it paces the heart when a natural beat does not come in time, within lower and upper rate limits and refractory periods, in several modes. \ovlabel{Origin} We took the timing cycle, the intervals and the modes from the specification. One step is one timer tick; the pacemaker is the system, and the heart is an adversarial environment. \ovlabel{Parameters} mode (DDD, VDD, DDI, VVI, ...), tick, the intervals, hysteresis, form.} \\
\addlinespace[7pt]
\ovname{sepsis\_\allowbreak{}bundle} & formalised & \LTLf & Levy et al., Critical Care Medicine 2018~\cite{levy2018sepsis} \\*[1pt]
\ovbody{Emergency treatment of sepsis: lactate, blood cultures before antibiotics, fluids and vasopressors within deadlines after recognition. \ovlabel{Origin} We took the treatment steps and their deadlines from the clinical guideline. We added discrete time, the split into staff (system) and patient (environment), limited staff, and delays in gaining venous access. \ovlabel{Parameters} bundle, staff, culture wait and access, deadlines of each element.} \\
\addlinespace[7pt]
\ovname{ventilator} & formalised & \LTL, \LTLf, \LTLfp & Bonfanti and Gargantini, ABZ 2024~\cite{bonfanti2024mlv} \\*[1pt]
\ovbody{Mechanical lung ventilator: modes, pressure-controlled and pressure-support breathing, pauses, a recruitment manoeuvre and alarms. \ovlabel{Origin} We modelled the requirements on the controller modes and breathing phases one by one. Pressures and flows are abstracted to Boolean signals of the environment. The user interface and most alarms are left out. \ovlabel{Note} Two pairs of requirements conflict (CONT.30 with CONT.22, AL.37 with CONT.42.1). The literal readings are kept as unrealizable instances, the repaired readings are options. \ovlabel{Parameters} inspiration and expiration times, trigger window, pressure-support limits, apnea lag, pauses, switch reading, who ends the run (\LTLf{}).} \\
\end{ovtable}

\begin{ovtable}
\caption{Traffic (6 families)}\label{tab:ov-traffic}\\
\toprule
Name & Type & Logics & Source \\
\midrule
\endfirsthead
\multicolumn{4}{l}{\footnotesize\itshape Traffic, continued}\\
\toprule
Name & Type & Logics & Source \\
\midrule
\endhead
\bottomrule
\endlastfoot
\ovname{airport\_\allowbreak{}tower} & adopted & \LTL, \LTLfp & Spectra student projects~\cite{spectraspecs} \\*[1pt]
\ovbody{Airport control tower: permissions for landings and take-offs on two runways under weather and bird restrictions, with a bus that crosses a runway. \ovlabel{Origin} We modelled the student specification again: permissions are given only for pending requests, and parking and passengers are left out. We added bounded response, and fairness of each weather condition on its own instead of all at once. \ovlabel{Parameters} fairness, response bound, rotation.} \\
\addlinespace[7pt]
\ovname{exterior\_\allowbreak{}lights} & formalised & \LTL, \LTLf, \LTLfp & Houdek and Raschke, ABZ 2020~\cite{houdek2020els} \\*[1pt]
\ovbody{Exterior lights of a car: direction blinking, tip blinking, hazard flashing and low beam, with flashing cycles that must be completed. \ovlabel{Origin} We modelled the requirements on these functions one by one, with a fixed number of ticks per second and Boolean brightness thresholds. The speed control system and the other lights are left out. \ovlabel{Note} Two requirements conflict with others (ELS-18 with ELS-16 and the Off switch, ELS-8 with ELS-11). The literal readings are kept, the repaired readings are options. \ovlabel{Parameters} functions, ticks per second, tip hold, minimum on time, readings of two requirements, who ends the run (\LTLf{}).} \\
\addlinespace[7pt]
\ovname{highway\_\allowbreak{}overtaking} & adopted & \LTL, \LTLf, \LTLfp & Esterle et al., IEEE CAVS 2020~\cite{esterle2020traffic} \\*[1pt]
\ovbody{A car overtakes a slower one on a two-lane motorway and obeys German traffic rules (no passing on the right, safe lane change, speed advantage). \ovlabel{Origin} We took the traffic rules, which the paper states as \LTL{} formulas. We added the task (overtake and return) and assumptions on the other, adversarial road users. \ovlabel{Parameters} deadline, lane hogging, gap, keep right, overtakers, passing time, dense traffic.} \\
\addlinespace[7pt]
\ovname{highway\_\allowbreak{}safety} & formalised & \LTL, \LTLf, \LTLfp & Leuschel et al., ABZ 2025~\cite{leuschel2025highway} \\*[1pt]
\ovbody{Safety controller for highway driving: it chooses speed, acceleration and braking between a lead car and a following car, without a collision. \ovlabel{Origin} We modelled the single-lane requirements of the case study with integer speeds and distances and one decision per second. The other cars are adversarial. \ovlabel{Note} The safe distance that the case study suggests is a continuous formula. A following car that moves and brakes in whole cycles needs more, and the controller then needs a gap to the lead car that is larger by one unit; a corrected distance is an option. \ovlabel{Parameters} maximum speed, acceleration, braking range, perception range, initial speeds and gaps, rear car, who ends the run (\LTLf{}).} \\
\addlinespace[7pt]
\ovname{parking\_\allowbreak{}lot} & adopted & \LTL, \LTLfp & Spectra student projects~\cite{spectraspecs} \\*[1pt]
\ovbody{Parking lot with a limited number of spots, gates for regular and VIP cars, and a pedestrian crossing. \ovlabel{Origin} We modelled the student specification again with the occupancy as a counter, one crossing and one exit, without its spot display and maintenance. We added that every waiting car gets in, and readings for the priority of VIPs and for cars that leave. \ovlabel{Parameters} spots, priority reading, leaving rule.} \\
\addlinespace[7pt]
\ovname{traffic\_\allowbreak{}light} & inspired & \LTL, \LTLfp & Bloem et al., TACAS 2015~\cite{bloem2015shield}; FHWA Traffic Signal Timing Manual 2008~\cite{fhwa2008signal} \\*[1pt]
\ovbody{Traffic light at an intersection with conflicting directions: minimum green, clearance time and bounded waiting. \ovlabel{Origin} Traffic lights are a standard example of synthesis; we took the timing rules from the engineering manual. We added the bound on the waiting time and the formulation with adversarial arrivals, which gives a threshold for this bound. \ovlabel{Parameters} phases, minimum green, clearance, waiting bound, actuation, form.} \\
\end{ovtable}

\begin{ovtable}
\caption{Smart contracts (8 families)}\label{tab:ov-contracts}\\
\toprule
Name & Type & Logics & Source \\
\midrule
\endfirsthead
\multicolumn{4}{l}{\footnotesize\itshape Smart contracts, continued}\\
\toprule
Name & Type & Logics & Source \\
\midrule
\endhead
\bottomrule
\endlastfoot
\ovname{commit\_\allowbreak{}reveal\_\allowbreak{}auction} & inspired & \LTL, \LTLf, \LTLfp & Solidity documentation~\cite{solidity_blind} \\*[1pt]
\ovbody{Sealed-bid auction as a contract: bidders commit to a bid and reveal it later; the contract determines the winner, keeps the deposit of unrevealed bids and pays refunds. \ovlabel{Origin} We took the two phases and the deposit rule from the blind auction in the Solidity documentation. We added comparison of the bids bit by bit, limited refunds per block and a deadline for them. Hashes are abstracted: a reveal is valid by assumption. \ovlabel{Parameters} bidders, bid bits, phase lengths, refund capacity and deadline.} \\
\addlinespace[7pt]
\ovname{contract\_\allowbreak{}control\_\allowbreak{}flows} & inspired & \LTLf & Finkbeiner et al., ATVA 2023~\cite{finkbeiner2023scsynt} \\*[1pt]
\ovbody{Control flows of smart contracts (tokens, auctions, voting, crowd funding, multi-signature wallets): the contract decides which calls succeed. \ovlabel{Origin} We took the idea and several contract types from the paper, which uses past-time temporal stream logic, and others from widely used contract libraries. We added the \LTLf{} formulation, in which calls are inputs and successes are outputs. \ovlabel{Parameters} contract, size, quorum, refunds, calls, who ends the run.} \\
\addlinespace[7pt]
\ovname{escrow\_\allowbreak{}appeals} & inspired & \LTL, \LTLf, \LTLfp & ERC-792 arbitration standard~\cite{erc792} \\*[1pt]
\ovbody{Escrow with arbitration: payment window, dispute, rulings within a deadline, appeals, and payment after the final ruling. \ovlabel{Origin} We took the stages from the arbitration standard. We added blocks as time steps, the deadlines, and an adversarial environment of buyer, appealing party and arbitrator. Fees and partial settlements are left out. \ovlabel{Parameters} window, arbitration time, appeal window, appeals, payment deadline.} \\
\addlinespace[7pt]
\ovname{htlc\_\allowbreak{}swap} & inspired & \LTLf & Herlihy, PODC 2018~\cite{herlihy2018swaps} \\*[1pt]
\ovbody{A routing node between two hashed time-locked contracts forwards a payment and must claim the incoming coins in time once the secret is revealed. \ovlabel{Origin} We took the swap protocol from the paper and the routing setting from the Lightning network. The node is the system; we added adversarial confirmation delays, which give a threshold for the time locks. \ovlabel{Parameters} incoming expiry, outgoing time lock, confirmation delay, forwarding.} \\
\addlinespace[7pt]
\ovname{liquidation\_\allowbreak{}keeper} & inspired & \LTL, \LTLf, \LTLfp & Aave V3 paper~\cite{aave3} \\*[1pt]
\ovbody{A keeper of a lending protocol liquidates a position when the price makes it unhealthy, before it is under-collateralised. \ovlabel{Origin} We took the liquidation threshold from lending protocols. We added one position whose health depends on a bounded price, an adversarial price, and a delay until a transaction is included. \ovlabel{Parameters} price range, thresholds, price step, inclusion delay, deadline.} \\
\addlinespace[7pt]
\ovname{optimistic\_\allowbreak{}dispute} & inspired & \LTLf & Kalodner et al., USENIX Security 2018~\cite{kalodner2018arbitrum} \\*[1pt]
\ovbody{Optimistic protocols, such as rollups, oracles and watchtowers: an honest verifier challenges invalid claims within a window and wins the bisection game. \ovlabel{Origin} We took the interactive bisection from the paper and the challenge windows from deployed protocols. The verifier is the system and gives the final one-step proof (in the paper, the other side does); we added an adversary that delays its transactions. \ovlabel{Parameters} challenge window, rounds, response time, censorship, claims, who ends the run.} \\
\addlinespace[7pt]
\ovname{social\_\allowbreak{}recovery} & inspired & \LTL, \LTLf, \LTLfp & Buterin, 2021~\cite{buterin2021recovery} \\*[1pt]
\ovbody{Recovery of a wallet by guardians: $k$ of $n$ must approve, and a security period lets the owner cancel a malicious recovery. \ovlabel{Origin} We took the scheme from the article and from deployed wallets. We added blocks as time steps and two cases with deadlines: a malicious recovery that is cancelled, and a lost key. A cancellation is one signal; in the deployed wallet it needs signatures of the owner and the guardians. \ovlabel{Parameters} guardians, threshold, security period, owner response, deadline.} \\
\addlinespace[7pt]
\ovname{validator\_\allowbreak{}staking} & inspired & \LTL, \LTLf, \LTLfp & Ethereum consensus specifications~\cite{ethconsensus} \\*[1pt]
\ovbody{A proof-of-stake validator with a backup signer votes in every epoch, never votes twice in one slot, and finally exits and withdraws. \ovlabel{Origin} We took the duties and the penalty for double votes from the Ethereum specifications. We added the backup signer and network partitions chosen by an adversary, in which a vote of the cut-off signer is seen late. \ovlabel{Parameters} epoch, partition length, unbonding delay, horizon.} \\
\end{ovtable}

\begin{ovtable}
\caption{Protocols and software (4 families)}\label{tab:ov-protocols}\\
\toprule
Name & Type & Logics & Source \\
\midrule
\endfirsthead
\multicolumn{4}{l}{\footnotesize\itshape Protocols and software, continued}\\
\toprule
Name & Type & Logics & Source \\
\midrule
\endhead
\bottomrule
\endlastfoot
\ovcategory{Protocols} \\*[2pt]
\ovname{lossy\_\allowbreak{}channel} & inspired & \LTL, \LTLf, \LTLfp & Tanenbaum and Wetherall, Computer Networks 2011~\cite{tanenbaum2011networks} \\*[1pt]
\ovbody{A go-back-N sender transmits packets over a channel that loses packets and acknowledgements. \ovlabel{Origin} We took the protocol from the textbook. The channel loses messages adversarially instead of at random: up to a budget in \LTLf{}; in \LTL{}, at most a given number in a row, or without a bound but fairly. \ovlabel{Parameters} packets, window, round-trip time, losses, retransmission budget, handshake, who ends the run (\LTLf{}).} \\
\addlinespace[7pt]
\ovname{tcp\_\allowbreak{}endpoint} & formalised & \LTL, \LTLf, \LTLfp & RFC 9293~\cite{rfc9293}; RFC 793~\cite{rfc793}; RFC 1122~\cite{rfc1122} \\*[1pt]
\ovbody{Connection management of a TCP endpoint: it opens and closes connections according to the TCP state diagram. \ovlabel{Origin} We took the states and transitions from the RFCs. User calls and incoming segments are Boolean events of an adversarial environment, one per step. Sequence numbers, data and retransmission are left out. \ovlabel{Note} The state diagram of RFC 793 contradicts an example in the same document (simultaneous open); RFC 1122 corrects it. We follow the correction and keep the old reading as an option. \ovlabel{Parameters} source RFC, TIME-WAIT reading, segment lifetime, who ends the run (\LTLf{}).} \\
\addlinespace[7pt]
\ovcategory{Software} \\*[2pt]
\ovname{history\_\allowbreak{}rules} & own & \LTLfp (native) & own design; background: Basin et al., JACM 2015~\cite{basin2015mfotl}; Aminof et al., IJCAI 2025~\cite{aminof2025ltlfplus} \\*[1pt]
\ovbody{An access manager whose rules are stated in the past tense: grant only while authorized, only after the checks in order, once per request; requests must be served again and again. \ovlabel{Origin} The access manager and its rules are our own. Past-time rules for access control are standard; we use them to exercise \PPLTLp{}, the past-time logic. \ovlabel{Parameters} resources, checks, revocation, lock, exclusive grants with resets, strict checks.} \\
\addlinespace[7pt]
\ovname{rw\_\allowbreak{}lock} & inspired & \LTL, \LTLfp & Courtois et al., CACM 1971~\cite{courtois1971rw} \\*[1pt]
\ovbody{Lock manager for readers and writers: shared reading, exclusive writing, and policies against starvation. \ovlabel{Origin} We took the problem and the two preference rules from the paper. We added the formulation with requests and grants, latency bounds, and clients that hold the lock for a bounded time or release it eventually. \ovlabel{Parameters} readers, writers, policy, hold bound, latency, form.} \\
\end{ovtable}

\begin{ovtable}
\caption{Requirement documents and law (4 families)}\label{tab:ov-requirements}\\
\toprule
Name & Type & Logics & Source \\
\midrule
\endfirsthead
\multicolumn{4}{l}{\footnotesize\itshape Requirement documents and law, continued}\\
\toprule
Name & Type & Logics & Source \\
\midrule
\endhead
\bottomrule
\endlastfoot
\ovcategory{Requirement documents} \\*[2pt]
\ovname{flight\_\allowbreak{}guidance} & formalised & \LTL, \LTLf, \LTLfp & Miller et al., NASA 2003~\cite{miller2003fgs} \\*[1pt]
\ovbody{Mode logic of an aircraft's flight guidance system: exactly one lateral and one vertical mode is active, depending on the pilot's switches and captured signals. \ovlabel{Origin} We modelled the lateral and vertical modes, the flight director and the autopilot of one side of the system from its state-machine tables. Parts of the tables are hard to read in the scanned document, so some conditions are our reading. \ovlabel{Note} Without priorities between events, simultaneous events demand two active modes at once, as the authors also observed. This reading is kept as an unrealizable instance. \ovlabel{Parameters} lateral and vertical modes, event reading, inertia, who ends the run (\LTLf{}).} \\
\addlinespace[7pt]
\ovname{fret\_\allowbreak{}fsm} & adopted & \LTL, \LTLf, \LTLfp & Mavridou et al., RE 2020~\cite{mavridou2020lm} \\*[1pt]
\ovbody{Two state machines from an industrial challenge by Lockheed Martin: an autopilot and its sensor, separately and composed. \ovlabel{Origin} We took the 13 requirements and their published formalization, which was made for model checking, and read them as a synthesis problem. \ovlabel{Note} The first version of the requirements is unrealizable, since two conditions overlap and demand different next states. The authors' second version repairs this; both are included. \ovlabel{Parameters} component, variant of the first requirement, requirement subset, inertia, state encoding, who ends the run (\LTLf{}).} \\
\addlinespace[7pt]
\ovcategory{Law} \\*[2pt]
\ovname{gdpr\_\allowbreak{}enforcer} & adopted & \LTL, \LTLf, \LTLfp & Hublet et al., ESORICS 2023~\cite{hublet2023gdpr} \\*[1pt]
\ovbody{A system that enforces the GDPR: personal data is used only with consent or on a legal ground, and requests for erasure and access are answered within deadlines. \ovlabel{Origin} We took the core provisions, which the paper formalizes in first-order temporal logic to enforce them on a running program. We instantiated them for a few data items and purposes, and added retention holds and a limited number of notifications per step. \ovlabel{Parameters} items, purposes, controllers, deadlines, retention holds, notification capacity, who ends the run (\LTLf{}).} \\
\addlinespace[7pt]
\ovname{meat\_\allowbreak{}sale} & formalised & \LTLf & Parvizimosaed et al., SoSyM 2022~\cite{parvizimosaed2022symboleo} \\*[1pt]
\ovbody{A contract on the sale of meat: delivery and payment obligations with suspension, resumption, termination and a late fee. \ovlabel{Origin} We took the clauses from the paper, which checks the contract for given properties. We ask for a strategy of the seller against the buyer, and added discrete time, a slow carrier and audits by the regulator. \ovlabel{Parameters} due dates, grace, carrier, resumption window, audits, horizon.} \\
\end{ovtable}

\begin{ovtable}
\caption{Business processes, data and scheduling (7 families)}\label{tab:ov-bpm}\\
\toprule
Name & Type & Logics & Source \\
\midrule
\endfirsthead
\multicolumn{4}{l}{\footnotesize\itshape Business processes, data and scheduling, continued}\\
\toprule
Name & Type & Logics & Source \\
\midrule
\endhead
\bottomrule
\endlastfoot
\ovcategory{Business processes} \\*[2pt]
\ovname{declare\_\allowbreak{}order\_\allowbreak{}to\_\allowbreak{}delivery} & adopted & \LTLf & Geatti et al., AAAI 2024~\cite{geatti2024declare} \\*[1pt]
\ovbody{The process from order to delivery in an online shop, as DECLARE constraints: the shop must keep its commitments if the customer behaves as assumed. \ovlabel{Origin} We took the example and its constraints from the paper. \ovlabel{Note} The paper's text and figure disagree on one constraint and one label. We follow the figure for the constraint and the text for the label; the constraint of the text is a variant. \ovlabel{Parameters} variant, assumptions, monitor encoding.} \\
\addlinespace[7pt]
\ovname{motor\_\allowbreak{}service\_\allowbreak{}composition} & inspired & \LTLf & De Giacomo et al., FoIKS 2024~\cite{degiacomo2024services} \\*[1pt]
\ovbody{Electric motors are manufactured by assigning each step to a machine or a human operator, which may break down or become unavailable. \ovlabel{Origin} We took the goal (DECLARE constraints) and the models of machines and operators from the paper. There, failures have probabilities; here, the environment decides adversarially, up to a budget. We added the concrete sets of machines and operators. \ovlabel{Parameters} service community, failure budget.} \\
\addlinespace[7pt]
\ovcategory{Data-aware processes} \\*[2pt]
\ovname{online\_\allowbreak{}auction} & inspired & \LTLf & Felli et al., AAAI 2022~\cite{felli2022arith}; Felli et al., AAAI 2023~\cite{felli2023monitoring} \\*[1pt]
\ovbody{A bidder with a budget competes with a rival in an online auction that ends when a timer expires. \ovlabel{Origin} We took the auction process from the papers, which verify and monitor it. We turned it into a game between two bidders, with bounded budgets and prices as counters. \ovlabel{Parameters} budget, rival budget, base price, timer, maximal increment.} \\
\addlinespace[7pt]
\ovname{tempctrl} & adopted & \LTL, \LTLf, \LTLfp & Faella and Parlato, ECAI 2024~\cite{faella2024ltlfmt} \\*[1pt]
\ovbody{A heating schedule for a day keeps the temperature above a limit within an energy budget. \ovlabel{Origin} We took the rules and values from the paper, which checks satisfiability over real and integer variables. We replaced the numbers by bounded counters in half degrees, made the heater the system, and added adversarial cold snaps. \ovlabel{Parameters} energy budget, hours, start and limit temperatures, disturbances.} \\
\addlinespace[7pt]
\ovname{ticket\_\allowbreak{}buying} & inspired & \LTLf & Gianola et al., IJCAI 2026~\cite{gianola2026monitoring} \\*[1pt]
\ovbody{An agent bookmarks the cheapest ticket on a marketplace and buys it before a deadline, while offers sell out. \ovlabel{Origin} We took the bookmark rule from the paper, which monitors a given agent. We synthesise the agent, with bounded prices, and added the purchase, the sell-outs and a guarantee that affordable offers come. \ovlabel{Parameters} prices, budget, window, sell-outs, deadline.} \\
\addlinespace[7pt]
\ovcategory{Scheduling} \\*[2pt]
\ovname{cyclic\_\allowbreak{}jobshop} & inspired & \LTL, \LTLfp & Hanen, EJOR 1994~\cite{hanen1994jobshop} \\*[1pt]
\ovbody{Job shop with recurring shifts: in every shift, jobs visit machines in a fixed order, and no machine does two operations at once. \ovlabel{Origin} We took the recurrent job shop as a problem class. We added the instances, and an environment that releases the jobs adversarially within each shift. \ovlabel{Parameters} instance, machines, seed, period, release window, form.} \\
\addlinespace[7pt]
\ovname{temporal\_\allowbreak{}scheduling} & own & \LTLf & own design \\*[1pt]
\ovbody{A scheduler executes stations under temporal rules, goals and a horizon, while the environment makes choices before and during the run; also job shops with setups, due dates, rush jobs and breakdowns. \ovlabel{Origin} Our own design. The instances are built around planted schedules, so that a solution is known to exist, with traps that punish a wrong order and variants made unrealizable on purpose. The rules are related to DECLARE templates. \ovlabel{Parameters} stations, rules, goals, horizon, environment window, traps, decoys, job-shop structure, breakdowns, expedited jobs, seed.} \\
\end{ovtable}

\begin{ovtable}
\caption{Games (11 families)}\label{tab:ov-games}\\
\toprule
Name & Type & Logics & Source \\
\midrule
\endfirsthead
\multicolumn{4}{l}{\footnotesize\itshape Games, continued}\\
\toprule
Name & Type & Logics & Source \\
\midrule
\endhead
\bottomrule
\endlastfoot
\ovname{breakout} & inspired & \LTLf & De Giacomo et al., ICAPS 2019~\cite{degiacomo2019bolts} \\*[1pt]
\ovbody{The game Breakout with the extra rule that the columns of bricks must be cleared from left to right. \ovlabel{Origin} We took the rule and the two kinds of agents from the paper, which learns to play. We abstracted the ball's physics to columns and let the environment deflect the ball adversarially, up to a budget. \ovlabel{Parameters} columns, rows, agent model, deviations.} \\
\addlinespace[7pt]
\ovname{chomp} & inspired & \LTLf & Gale, Amer. Math. Monthly 1974~\cite{gale1974chomp} \\*[1pt]
\ovbody{Chomp on an $m\times n$ chocolate bar: the players bite in turn, and the one who takes the poisoned square loses. \ovlabel{Origin} We took the game, whose winner is known by an argument that gives no strategy. The formulation and an L-shaped variant, which equals Nim with two heaps, are ours. \ovlabel{Parameters} rows, columns, shape, first player.} \\
\addlinespace[7pt]
\ovname{counter\_\allowbreak{}requests} & adopted & \LTL, \LTLf, \LTLfp & Zhu et al., AAAI 2020~\cite{zhu2020fairness}; Aminof et al., IJCAI 2024~\cite{aminof2024multitier} \\*[1pt]
\ovbody{A counter of $n$ bits must reach its maximum, but it may be incremented only on requests of the environment. \ovlabel{Origin} We re-created the original instances and checked them for equality. A further variant from the second paper, where requests are assumed for the first $m$ steps, is encoded from its text. The \LTL{} version keeps the paper's fairness and stability assumptions. \ovlabel{Fixed} The paper's index range mentions a bit that does not exist; we follow the original files. \ovlabel{Parameters} variant, bits, requests.} \\
\addlinespace[7pt]
\ovname{double\_\allowbreak{}counters} & adopted & \LTLf & Tabajara and Vardi, IJCAI 2019~\cite{tabajara2019partitioning} \\*[1pt]
\ovbody{Two counters: the environment increments one, and the system must catch up with the other. \ovlabel{Origin} We re-created the original instances and checked small ones for equality. \ovlabel{Parameters} bits.} \\
\addlinespace[7pt]
\ovname{k\_\allowbreak{}in\_\allowbreak{}a\_\allowbreak{}row} & inspired & \LTLf & classic games \\*[1pt]
\ovbody{Tic-tac-toe on an $m\times n$ board with $k$ in a row, and Connect Four with boards and rows of any size, against the environment. \ovlabel{Origin} The games are folklore; the formulation is ours. The verdicts of small boards are computed by an explicit game solver. \ovlabel{Parameters} rows, columns, $k$, first player, goal (win, draw), gravity.} \\
\addlinespace[7pt]
\ovname{key\_\allowbreak{}door\_\allowbreak{}lava} & adopted & \LTLf & Shukla et al., ICAPS 2024~\cite{shukla2024keydoor} \\*[1pt]
\ovbody{A grid with keys, a door and lava: pick up a key, open the door, reach the goal, never touch the lava. \ovlabel{Origin} We took the map, the actions and the objective from the paper, where an agent learns the task. We translated the objective to \LTLf{} and added an optional adversary that makes moves slip. \ovlabel{Parameters} keys, drive model, slips.} \\
\addlinespace[7pt]
\ovname{minecraft} & formalised & \LTLf & Andreas et al., ICML 2017~\cite{andreas2017sketches}; De Giacomo et al., ICAPS 2019~\cite{degiacomo2019bolts} \\*[1pt]
\ovbody{Crafting tasks as in Minecraft: collect resources on a map and use workstations to build ten kinds of objects. \ovlabel{Origin} We took the ten tasks from the first paper and the map and actions from the code of the second, which learns them. We translated the tasks to \LTLf{} and added an optional adversary that makes moves slip. \ovlabel{Parameters} tasks, order, drive model, slips, crowd.} \\
\addlinespace[7pt]
\ovname{nim} & adopted & \LTLf & Tabajara and Vardi, IJCAI 2019~\cite{tabajara2019partitioning} \\*[1pt]
\ovbody{Nim against the environment: the players take tokens from heaps in turn, and the one who takes the last token loses. \ovlabel{Origin} We re-created the original instances and checked small ones for equality, and added versions over an arena. \ovlabel{Fixed} In the published files, the system moves first (Moore) although a move takes effect in the same step, so most are unrealizable even where the system wins the game. The re-created files keep this, the arena versions have the verdict of the game. SYNTCOMP has since switched its files to Mealy. \ovlabel{Parameters} heaps, tokens.} \\
\addlinespace[7pt]
\ovname{pacman\_\allowbreak{}mimicking} & adopted & \LTL, \LTLf, \LTLfp & De Giacomo et al., JAIR 2023~\cite{degiacomo2023mimicking} \\*[1pt]
\ovbody{Pac-Man escapes from ghosts that walk through walls, or eats all candies before they catch him. \ovlabel{Origin} We took the game and the safety rule from the paper. There, the ghosts decide when the play ends; in \LTLf{}, we replaced this by a fixed number of steps or by the last candy. The mazes are ours. \ovlabel{Fixed} The paper allows ``horizontal or diagonal'' moves, but its definition of Pac-Man's moves is horizontal and vertical. We read ``diagonal'' as ``vertical'', also for the ghosts. \ovlabel{Parameters} size, ghosts, goal, horizon, candies, maze, first mover.} \\
\addlinespace[7pt]
\ovname{sapientino} & adopted & \LTLf & De Giacomo et al., ICAPS 2019~\cite{degiacomo2019bolts} \\*[1pt]
\ovbody{An educational robot game: visit coloured cells in the order of the colours and beep on them. \ovlabel{Origin} We took the map, the colours and the actions from the paper and its code. The paper learns the task and prints only a fragment of the formula, which we completed. We added an optional adversary that makes moves slip. \ovlabel{Parameters} colours, visits per colour, drive model, slips.} \\
\addlinespace[7pt]
\ovname{single\_\allowbreak{}counter} & adopted & \LTLf & Tabajara and Vardi, IJCAI 2019~\cite{tabajara2019partitioning} \\*[1pt]
\ovbody{A counter of $n$ bits, incremented on requests of the environment, must overflow. \ovlabel{Origin} We re-created the original instances and checked them on short traces. \ovlabel{Note} The published files use a strong next operator in an assumption, so the agent can also win vacuously, by ending the trace after a step without a request. We reproduce this; the verdict is the same. \ovlabel{Parameters} bits.} \\
\end{ovtable}

\begin{ovtable}
\caption{Patterns and stress tests (14 families)}\label{tab:ov-artificial}\\
\toprule
Name & Type & Logics & Source \\
\midrule
\endfirsthead
\multicolumn{4}{l}{\footnotesize\itshape Patterns and stress tests, continued}\\
\toprule
Name & Type & Logics & Source \\
\midrule
\endhead
\bottomrule
\endlastfoot
\ovname{contrary\_\allowbreak{}to\_\allowbreak{}duty} & own & \LTL, \LTLf, \LTLfp & own design; background: Prakken and Sergot, Studia Logica 1996~\cite{prakken1996ctd}; Governatori and Rotolo, AJL 2006~\cite{governatori2006ctd} \\*[1pt]
\ovbody{Chains of obligations: if an obligation is violated, a reparation becomes due, whose violation triggers the next, up to a depth. \ovlabel{Origin} The formulas are ours; the notion comes from deontic logic. \ovlabel{Parameters} channels, windows, obligations, depth, lead, deadline, readings.} \\
\addlinespace[7pt]
\ovname{declare\_\allowbreak{}env\_\allowbreak{}end} & inspired & \LTL, \LTLfp & Geatti et al., AAAI 2024~\cite{geatti2024declare} \\*[1pt]
\ovbody{DECLARE constraints that must hold at whatever moment the environment ends the process. \ovlabel{Origin} We took four templates from the paper. There, the system ends the process and often wins by stopping early; here, the environment ends it, which \LTLf{} cannot express but \LTLfp{} can. \ovlabel{Parameters} pairs, conflicts, chains.} \\
\addlinespace[7pt]
\ovname{delay\_\allowbreak{}line} & own & \LTL, \LTLf, \LTLfp & own design \\*[1pt]
\ovbody{The output must repeat the input of $n$ steps before: a small formula that needs exponential memory. \ovlabel{Origin} Our own stress test, after a classic example from automata theory. \ovlabel{Parameters} delay $n$, word width, who ends the run, deadline.} \\
\addlinespace[7pt]
\ovname{dwyer\_\allowbreak{}scopes} & adopted & \LTL, \LTLf, \LTLfp & Dwyer et al., ICSE 1999~\cite{dwyer1999patterns}; Konrad and Cheng, ICSE 2005~\cite{konrad2005realtime} \\*[1pt]
\ovbody{The property patterns of Dwyer et al. in all scopes (global, before, after, between, after-until), inside windows that the environment opens and closes. \ovlabel{Origin} We took the patterns, which were made for verification, and the bounded response of the second paper. We added the split into inputs and outputs, a finite-trace reading and nested scopes. \ovlabel{Note} In the catalogue, the pattern ``precedence after Q'' checks some occurrence of Q, not the first one. \ovlabel{Parameters} pattern, scope, depth, bounds, windows, triggers.} \\
\addlinespace[7pt]
\ovname{gf\_\allowbreak{}pattern} & adopted & \LTLf & Xiao et al., AAAI 2021~\cite{xiao2021onthefly} \\*[1pt]
\ovbody{The formula $\mathsf{G}\,p_1 \wedge \mathsf{F}\,p_2 \wedge \dots \wedge \mathsf{F}\,p_n$, always unrealizable. \ovlabel{Origin} We re-created the original instances, with other splits into inputs and outputs as options. \ovlabel{Parameters} $n$, split.} \\
\addlinespace[7pt]
\ovname{ltlfplus\_\allowbreak{}literature} & adopted & \LTL, \LTLfp & Hausmann et al., KR 2025~\cite{hausmann2025kr}; De Giacomo et al., arXiv 2026~\cite{degiacomo2026obligations} \\*[1pt]
\ovbody{The formulas with which the first synthesis tools for \LTLfp{} and \PPLTLp{} were evaluated: counter games and patterns of quantifiers. \ovlabel{Origin} No files were published, so we took the formulas from the papers. We added equivalent \LTL{} formulas, \PPLTLp{} versions and a further counter game. \ovlabel{Note} The two published counter games are realizable only for a trivial reason: the system controls a signal in the premise and can falsify it. Our further counter game drops this premise. \ovlabel{Parameters} pattern, size, counter.} \\
\addlinespace[7pt]
\ovname{minimization\_\allowbreak{}patterns} & own & \LTL, \LTLfp & own design; background: Tabakov and Vardi, RV 2010~\cite{tabakov2010} \\*[1pt]
\ovbody{Twelve timing shapes (bounded response, windows, chains, copies) for which minimizing intermediate automata pays off. \ovlabel{Origin} Our own collection; two shapes also occur in the cited work. Each is available in nested and flat form. \ovlabel{Parameters} pattern, size $n$, partition, form, Moore / Mealy.} \\
\addlinespace[7pt]
\ovname{mission\_\allowbreak{}patterns} & adopted & \LTL, \LTLf, \LTLfp & Menghi et al., TSE 2021~\cite{menghi2021missions} \\*[1pt]
\ovbody{The specification patterns for robotic missions (visit, patrol, ordered, avoid, react, ...) on a robot in a grid. \ovlabel{Origin} We took the 22 formula templates from the paper. We added the grid, the split into robot and environment, random combinations of patterns, and a finite reading for \LTLf{} (patrolling becomes a number of rounds). \ovlabel{Parameters} patterns, map, locations, actions, stimuli and their budget, rounds, who ends the run (\LTLf{}).} \\
\addlinespace[7pt]
\ovname{random\_\allowbreak{}conjunctions} & adopted & \LTLf & Zhu et al., IJCAI 2017~\cite{zhu2017symbolic} \\*[1pt]
\ovbody{Random conjunctions of $L$ basic formulas over disjoint variables. \ovlabel{Origin} We took the 200 basic formulas and the construction from the benchmark files of LydiaSyft. The original random choices are not published, so our conjunctions are new draws. \ovlabel{Parameters} $L$, seed.} \\
\addlinespace[7pt]
\ovname{random\_\allowbreak{}models} & inspired & \LTLf & Geatti et al., AAAI 2024~\cite{geatti2024declare} \\*[1pt]
\ovbody{Random DECLARE models, in which the constraints are split into assumptions on the environment and guarantees. \ovlabel{Origin} We took the templates and the rule for splitting the constraints from the paper; the random generator is ours. \ovlabel{Parameters} environment and controller activities, constraint counts, templates, seed.} \\
\addlinespace[7pt]
\ovname{reactive\_\allowbreak{}patterns} & own & \LTL, \LTLf, \LTLfp & own design \\*[1pt]
\ovbody{One schema for each design pattern of reactive specifications: response, bounded response, cancellation, counting, listening, and others. \ovlabel{Origin} Our own collection of the patterns that we used in the other families, with explicit control over who ends the run. \ovlabel{Parameters} schema, size, termination, grace, budgets, cancellation mode.} \\
\addlinespace[7pt]
\ovname{succinctness} & adopted & \LTLf & De Giacomo et al., KR 2020~\cite{degiacomo2020transducers} \\*[1pt]
\ovbody{Formulas whose smallest automaton is doubly exponential in $n$, although a winning strategy is easy to find. \ovlabel{Origin} We took the formula from a proof in the paper and added the split into inputs and outputs and a window for the command. \ovlabel{Fixed} As printed, the scope of a disjunction is too narrow; it must cover both conjuncts. \ovlabel{Parameters} $n$, earliest and latest command.} \\
\addlinespace[7pt]
\ovname{templates} & adopted & \LTLf & Geatti et al., AAAI 2024~\cite{geatti2024declare} \\*[1pt]
\ovbody{Each of the 18 DECLARE templates alone, with every assignment of the activities to the two players. \ovlabel{Origin} We took the templates and their formulas from the paper, which has no benchmarks; the systematic split between the players is ours. The family serves as a unit test. \ovlabel{Parameters} template, owners, monitor encoding.} \\
\addlinespace[7pt]
\ovname{u\_\allowbreak{}pattern} & adopted & \LTLf & Xiao et al., AAAI 2021~\cite{xiao2021onthefly} \\*[1pt]
\ovbody{The formula $p_1 \mathbin{\mathsf{U}} (p_2 \mathbin{\mathsf{U}} (\dots \mathbin{\mathsf{U}} p_n))$. \ovlabel{Origin} We re-created the original instances. \ovlabel{Note} The original instance for $n = 1$ is trivially unrealizable, since its only variable is an input. \ovlabel{Parameters} $n$.} \\
\end{ovtable}

\end{document}